\ifx\pdfsuppresswarningpagegroup\undefined\else\pdfsuppresswarningpagegroup=1\fi\relax
\RequirePackage{silence}
\PassOptionsToPackage{unicode, pdfprintscaling=None, colorlinks}{hyperref}

\documentclass[
10pt, twocolumn, english,
aps, pra,
longbibliography,
superscriptaddress,
amsmath, amssymb,
floatfix
]{revtex4-2}

\usepackage{graphicx}
\usepackage{booktabs}
\usepackage{bm}
\usepackage{braket}
\usepackage[dvipsnames]{xcolor}
\usepackage{hyperref}
\usepackage{capt-of}

\graphicspath{{Figures/}}

\makeatletter
\newcommand\showtitleinbib{{\escapechar=`\\ \immediate\write\@auxout{%
			\csname citation{REVTEX42Control}\endcsname^^J%
			\csname citation{apsrev42Control}\endcsname
}}}
\makeatother

\begin{document}
	
	\preprint{APS/123-QED}
	
	\title{Prediction of Trotter Errors in Long-Time Molecular Hamiltonian Simulation via Spectral Analysis}
	
	\author{Jack Morgan}
	\affiliation{Computing and Artificial Intelligence Division (CAI-3),%
		Los Alamos National Laboratory, Los Alamos, New Mexico 87545, USA}
	\affiliation{The University of Chicago, Chicago, Illinois 60637, USA}
	
	\author{Shamminuj Aktar}
	\affiliation{Computing and Artificial Intelligence Division (CAI-3),%
		Los Alamos National Laboratory, Los Alamos, New Mexico 87545, USA}
	
	\author{Abhijith Jayakumar}
	\affiliation{Theoretical Division, %
		Los Alamos National Laboratory, Los Alamos, New Mexico 87545, USA}
	
	\author{Stephan Eidenbenz}
	\affiliation{Computing and Artificial Intelligence Division (CAI-3),%
		Los Alamos National Laboratory, Los Alamos, New Mexico 87545, USA}
	
	\date{\today}
	
	\begin{abstract}
		Accurately predicting Trotter errors at long evolution times is important for estimating the resources required for quantum Hamiltonian simulation. Conventional operator-norm bounds can overestimate state-specific errors by several orders of magnitude and fail to capture their temporal structure.
		We systematically investigate Trotter state errors in molecular electronic-structure Hamiltonians evolved from the Hartree--Fock state. Across approximately 436{,}000 exactly computed state errors spanning nine diatomic molecules, two basis sets, active spaces from six to twelve qubits, and three Trotter orders, we observe widespread oscillatory behavior rather than monotonic error growth. Using leading-order perturbation theory, we show how eigenvalue gaps, initial-state overlaps, and Trotter-induced couplings determine the frequencies and amplitudes of these oscillations. At step size $\delta t=0.5$, this approximation is within ten percent of the exact state error for 91.7 percent of samples in our validation set.
		Guided by this insight, we decompose the perturbative error into oscillation frequencies and find that a few dominant lines govern the oscillation in most cases. We develop two Ansatz functions inspired by this structure and demonstrate that they can learn oscillations in simulated data that extrapolate to much longer evolution times. Fitted to exactly simulated errors with $T\le100$, our most accurate Ansatz predicts the state error at $T=1000$ to $1010$ with a typical error of about 8 percent, while the commutator bound overestimates the error in the same range by three to four orders of magnitude.
		Our results show how the spectral structure of Trotter errors can be exploited to obtain informative, state-dependent long-time error estimates, potentially enabling more realistic quantum simulation resource assessments.
	\end{abstract}
	
	\maketitle
	
	\section{Introduction}
	\label{sec:intro}
	Hamiltonian simulation is a leading application through which fault-tolerant quantum computers may offer an advantage~\cite{lloyd1996,reiher2017}. Simulating a Hamiltonian $H$ means applying its time-evolution operator $e^{-iHT}$ to an initial state $|\psi_0\rangle$. This operation is  fundamental to studying real-time dynamics of quantum systems and is also an important ingredient in a number of quantum algorithms, including quantum phase estimation (QPE)~\cite{kitaev1995,aspuruguzik2005}. On gate-based hardware, the unitary $e^{-iHT}$ must be decomposed into native gates. When the Hamiltonian $H=\sum_j c_jP_j$ is a weighted sum of non-commuting Pauli terms, a standard approach is to use product formulas (also known as \emph{Trotterization}) ~\cite{trotter1959,suzuki1990}, which introduce an approximation error that propagates into the algorithm invoking the simulation.
	
	In a standard product formula, the evolution time $T$ is divided into $r=T/\delta t$ steps, where smaller steps reduce the error at the cost of circuit depth, while the product-formula order $p$ trades gates per step against a higher power of $\delta t$ in the leading error. In practical applications, these parameters must be chosen without knowing the exact simulation error, since the target systems may be too large to simulate classically. In practice, the choice of these parameters are informed by upper-bounds on the error. Fundamentally, these errors originate from the failure of the individual terms to commute, forming the basis of operator-norm results such as the nested-commutator bounds of Childs \textit{et al.}~\cite{childs2021}. 
	
	Existing commutator bounds results bound this error in operator norm, which is the worst-case operator error over all initial states. However, quantum algorithms generally operate on specific, physically motivated states, for which the actual error can be orders of magnitude smaller~\cite{babbush2015,poulin2015,Heyl2019,tran2020,sahinoglu2021,burgarth2024}. Furthermore, conventional bounds grow linearly with $T$ at fixed $\delta t$ and do not characterize the temporal structure of the error. Hence gaining better understanding and predictive control over state specific Trotter errors can have a direct impact on quantum resource estimates.
	
	We therefore study the state error
	\begin{equation}
		\epsilon(T)=
		\bigl\|e^{-iHT}|\psi_0\rangle
		-S_p(\delta t)^r|\psi_0\rangle\bigr\|_2,
		\label{eq:state_error}
	\end{equation}
	the $\ell_2$ (Euclidean) distance between the exactly
	evolved state and its approximation after $r$ steps
	of the order-$p$ product formula $S_p$. Throughout this work, we use the Hartree--Fock state $|\mathrm{HF}\rangle$~\cite{szabo1996,roothaan1951} as the initial state. It is inexpensive to prepare and is commonly employed in molecular QPE calculations because it can have substantial overlap with the ground state near equilibrium geometries~\cite{aspuruguzik2005,mcardle2020}. The analysis itself is not restricted to this choice of initial state.
	
	The behavior of errors at long evolution times is particularly important because finite, isolated quantum systems do not generally converge to a fixed pure state under unitary evolution. Instead, the populations of Hamiltonian eigenstates remain constant while their relative phases continue to evolve. This persistent spectral dynamics can produce complex oscillations even when physical observables appear to equilibrate~\cite{polkovnikov2011,dAlessio2016}.
	
	A primary application of Hamiltonian simulation is QPE for molecular ground-state energy estimation. QPE implements controlled time evolution over a range of durations, with the longest evolutions often dominating the computational cost. Tighter characterization of Trotter error could therefore improve resource estimates and inform the choice of step size and product-formula order~\cite{poulin2015,reiher2017}. However, QPE performance is ultimately determined by eigenphase errors and eigenstate overlaps, which are not directly characterized by the state-distance metric considered here. Our results therefore provide insight relevant to QPE rather than direct guarantees on estimated energies.
	
	More directly, accurate time evolution is essential for computing time-dependent molecular observables, correlation functions, and response properties~\cite{kassal2008,mcardle2020}. For an observable $O$, the error in its expectation value is bounded by $2\|O\|\epsilon(T)$. Consequently, understanding whether state errors grow monotonically, saturate, or oscillate is directly relevant to the reliability and computational cost of such simulations.
	
	Our primary observation is that Trotter state error does not generally grow monotonically with evolution time. Across approximately 436{,}000 exactly computed state errors spanning nine diatomic molecules, two basis sets, active spaces from six to twelve qubits, and three product-formula orders, we observe widespread oscillatory behavior, including substantial reductions in error following earlier peaks. The perturbative validation and spectral analysis are restricted to ten-qubit Hamiltonians, as both are computationally expensive and the perturbative expression does not explicitly depend on qubit count. Our contributions are as follows.
	
	\begin{itemize}
		\item We systematically characterize oscillations in Trotter state error for nine diatomic molecules across a range of Trotter orders and step sizes.
		
		\item We use leading-order perturbation theory to explain the observed state-error oscillations through the Hamiltonian eigenspectrum and the leading Trotter correction operator~\cite{YiCrosson2022,Zhou2026}. We validate the resulting expression against exact simulation at ten qubits, finding agreement within ten percent for 91.7 percent of samples at $\delta t=0.5$.
		
		\item We derive an exact spectral decomposition of the leading-order perturbative error into oscillatory contributions, identifying the eigenstate couplings and energy gaps responsible for the observed dynamics. 
		
		\item We construct two theory-inspired functional Ans\"atze and demonstrate that fits using short-time simulation data ($T\le100$) can predict errors at $1000\le T\le1010$. At ten qubits, pooling all three product-formula orders, the real-form Ansatz achieves typical multiplicative prediction errors of approximately 11--12 percent, while the commutator bound overestimates the state error by three to four orders of magnitude.
	\end{itemize}
	
	Although these fits do not provide rigorous guarantees, their predictive performance illustrates the potential of spectrally informed, state-dependent error estimates.
	
	The rest of the paper is organized as follows. Section~\ref{sec:related} reviews related work. Section~\ref{sec:observation} presents the dataset and the oscillation. Section~\ref{sec:theory} derives the perturbative expression and Section~\ref{sec:validation} tests the expression against exact simulation across molecules and time ranges. Section~\ref{sec:vanalysis} analyzes the structure of the leading correction operator, decomposes the perturbative error into an exact line spectrum, and uses that spectrum to explain the oscillation. Section~\ref{sec:fitting} turns the resulting functional form into an empirical fit and measures how far it extrapolates, and Section~\ref{sec:discussion} discusses the implications.

	\begin{table*}[t!]
		\centering
		\caption{Parameters of the simulated dataset. Panel (a) defines the Hamiltonians and panel (b) the Trotterized evolutions run on each of them. The last column builds each total from the rows above it. A \emph{series} is the state error of one Hamiltonian, at one Trotter order $p$ and one step size $\delta t$, evaluated at every listed evolution time, starting from the Hartree--Fock state. Each Hamiltonian is normalized to $H_{\mathrm{norm}}$ as described in the text, so $T$ and $\delta t$ are dimensionless.}
		\label{tab:dataset}
		\begin{tabular}{p{0.17\linewidth}p{0.47\linewidth}p{0.28\linewidth}}
			\toprule
			Parameter & Values & Count \\
			\midrule
			\multicolumn{3}{l}{\textit{(a) Hamiltonians}} \\[0.2em]
			Molecules & H-H, He-H, He-He, Li-H, Li-Li, Be-H, Be-Be, B-H, B-B & 9 \\
			Basis sets & hgbs-5 for all nine; sto-6g for Li-H, Li-Li, Be-H, Be-Be, B-H, B-B & $9+6=15$ molecule--basis pairs \\
			Bond lengths & 10 per pair, from $0.6$ to $3.0\,L_{\mathrm{eq}}$ & $15\times10=150$ \\
			Active spaces & 6, 8, 10 and 12 qubits, one active space per qubit count, Jordan--Wigner mapping & $150\times4=$ \textbf{600 Hamiltonians} \\
			Initial state & Hartree--Fock state of each active space & 1 per Hamiltonian \\
			\midrule
			\multicolumn{3}{l}{\textit{(b) Trotterized evolution}} \\[0.2em]
			Trotter orders $p$ & 1, 2, 4 & 3 \\
			Term ordering & ascending coefficient magnitude & same in every Trotter step \\
			Step sizes $\delta t$ & 0.5, 1.0 & $3\times2=6$ settings per Hamiltonian \\
			Series & one Hamiltonian at one $(p,\delta t)$ setting & $600\times6=$ \textbf{3{,}600} (1{,}800 per $\delta t$) \\
			Evolution times $T$ & integers 1--110 and 1000--1010 & $110+11=121$ per series \\
			State errors & one per series and evolution time & $3{,}600\times121=$ \textbf{435{,}600} \\
			\bottomrule
		\end{tabular}
	\end{table*}
	\section{Related Work}
	\label{sec:related}
	Rigorous Trotter-error bounds based on nested commutators were developed by Childs et al.~\cite{childs2021}, but can substantially overestimate state-specific errors. For molecular Hamiltonians, earlier studies found that Trotter errors in ground-state energies are far smaller than worst-case estimates~\cite{babbush2015,poulin2015} and are tracked more closely by perturbative estimates than by norm-based bounds~\cite{mehendale2023}. Burgarth et al.~\cite{burgarth2024} developed explicit state-dependent strong-error bounds, including for higher-order product formulas and unbounded Hamiltonians. Heyl et al.~\cite{Heyl2019} demonstrated bounded long-time errors in local observables through quantum localization, while Sieberer et al.~\cite{Sieberer2019} related Trotter-error behavior to regular and chaotic dynamics in collective spin systems. Yi and Crosson~\cite{YiCrosson2022} used spectral perturbation theory to obtain improved bounds for initial states supported on low-dimensional spectral subspaces, with implications for QPE, and Layden~\cite{layden2022} explained why first-order product formulas can exhibit unexpectedly small errors. 
	
	Recently, Maxwell et al.~\cite{maxwell2026} developed effective-Hamiltonian methods for practical Trotter-error estimation and showed that, in their asymptotic regime, the diagonal elements of the correction in the eigenbasis determine the improved scaling. Most directly, Zhou et al.~\cite{Zhou2026} derived a closely related leading-order expression for Trotter state error and identified oscillatory error suppression and revivals in spin models. Thus, oscillatory Trotter errors and their perturbative origins are established phenomena. Existing extrapolation methods combine results at several step sizes to estimate the $\delta t\to0$ limit~\cite{endo2019,rendon2024}, whereas we extrapolate in evolution time at a fixed step size. 
	
	Our work complements these results through a systematic characterization of molecular electronic-structure Hamiltonians, an explicit analysis of their oscillation spectra, and the use of theory-informed functional fits to predict state errors far beyond the fitted evolution-time window.

	\section{The observed oscillation}
	\label{sec:observation}
	
	\subsection{Dataset}
	\label{sec:dataset}
	
	We study nine diatomic molecules: H-H, He-H, He-He, Li-H, Li-Li, Be-H, Be-Be, B-H and B-B. The molecules are generated in the basis sets listed in Table~\ref{tab:dataset}, at ten bond lengths per molecule per basis, spanning compressed through stretched geometries, and in active spaces from six to twelve qubits under the Jordan--Wigner mapping~\cite{jordanwigner1928}. The ten bond lengths span $0.6\,L_{\mathrm{eq}}$ to
	$3.0\,L_{\mathrm{eq}}$, including both endpoints, where $L_{\mathrm{eq}}$ is the sum of the single-bond covalent radii of Pyykk\"o and Atsumi~\cite{pyykko2009}. All nine are generated in the hgbs-5 basis. The sto-6g basis is also used for the six molecules for which the basis is applicable in this active-space range. Both basis sets are taken from the Basis Set Exchange~\cite{pritchard2019}. The Hamiltonians are generated with the Quantum Hamiltonian Analysis Toolkit~\cite{krueger2026,qhat}, which uses PySCF~\cite{sun2020} for the Hartree--Fock calculation~\cite{szabo1996} and active-space construction and OpenFermion~\cite{mcclean2020} for the qubit mapping. The state-error calculation is adapted from the same toolkit for this parameter sweep. Every trajectory starts from the Hartree--Fock state of its active space, which under the Jordan--Wigner mapping is a single computational-basis state with the occupied active spin-orbitals set to one.
	
	Before evolution, the identity term of each Hamiltonian, which only shifts the spectrum, is removed, and the remainder is rescaled to $H_{\mathrm{norm}}=(\pi/\mathcal{N})\sum_{j:P_j\neq I}c_jP_j$ with $\mathcal{N}=2\max(1,\lambda)$ and $\lambda=\sum_{j:P_j\neq I}|c_j|$ in hartree, so that its spectrum lies within $[-\pi/2,\pi/2]$. Evolution times $T$ and step sizes $\delta t$ are therefore dimensionless, and $\delta t\,\|H_{\mathrm{norm}}\|\le\pi\delta t/2$. For each Hamiltonian we sweep Trotter orders $p\in\{1,2,4\}$ and step sizes $\delta t\in\{0.5,1.0\}$. Within each Trotter step the terms are applied in ascending order of coefficient magnitude $|c_j|$, with lexicographic Pauli-string tie-breaking. The integer evolution times run from $1$ to $110$ together with a far window from $1000$ to $1010$. This gives 600 Hamiltonians and 1{,}800 series at each step size. The exact reference state is obtained by direct exponentiation, and the error is the norm of Equation~\eqref{eq:state_error}. The perturbative validation of Section~\ref{sec:validation} covers both step sizes at ten qubits and shows that the estimate degrades at the larger one. Table~\ref{tab:dataset} summarizes the dataset.
	
	\subsection{Oscillation in time}
	\label{sec:oscillation}
	
\begin{figure*}[tbp]
		\centering
		\includegraphics[width=\linewidth]{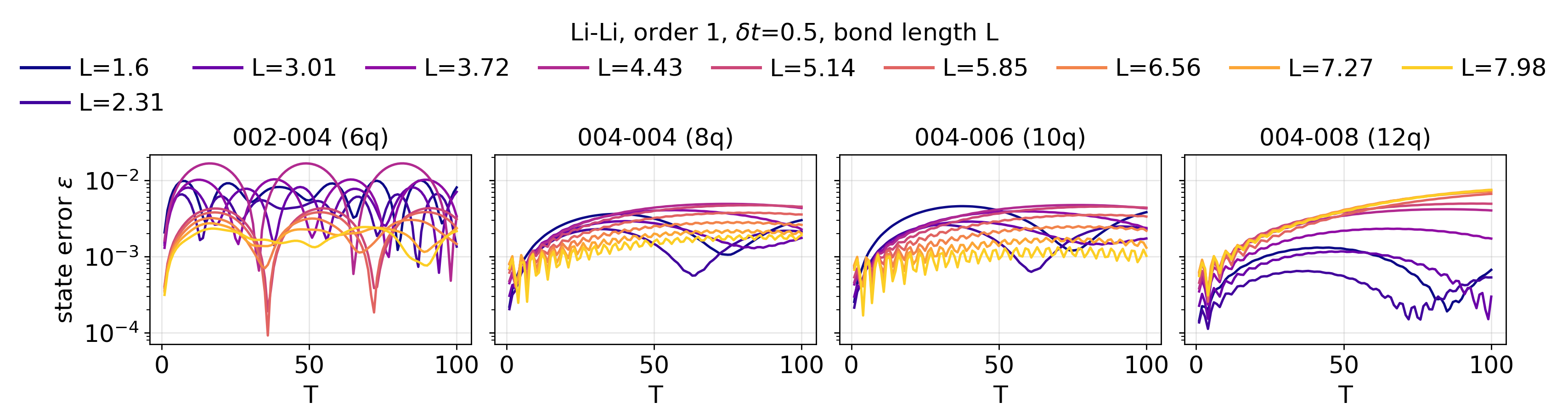}
		\caption{State error of Li--Li as a function of evolution time using the first-order product formula with $\delta t=0.5$, for $1\le T\le100$, one panel per active space and one line per bond length, on a logarithmic vertical axis. The title of each subplot identifies the active space in the format ``number of active occupied orbitals -- number of active vacant orbitals (number of qubits)'', and $L$ is the bond length in angstroms. Every trajectory starts from the Hartree--Fock state of its active space. Each series resembles the sum of a small number of sinusoids of different amplitudes and frequencies.}
		\label{fig:observation}
	\end{figure*}

	Figure~\ref{fig:observation} shows the state error of Li--Li as a function of evolution time using the first-order product formula with $\delta t=0.5$, for every bond length and active space in the dataset. The error does not grow steadily. It rises over the first few steps and then rises and falls repeatedly, with minima that reach an order of magnitude below the neighboring maxima on several panels. The frequency and amplitude of the oscillations vary across active spaces and bond lengths. 
	
	To measure how common this behavior is, we examine each series in the dataset, defined by one Hamiltonian, Trotter order, and step size, over the unit-spaced range $1\le T\le100$ and record whether it is monotonic or falls below an earlier peak. Appendix~\ref{app:grids} gives similar figures for every molecule and Trotter order. Of the 3{,}600 series, 98 percent reach a peak at some point in the range of data. For the remaining 84 series, the error is monotonic over the sampled range, although it may oscillate at longer evolution times. The share of series that reach a peak is 99, 94 and 99.7 percent at orders one, two and four, and 98 percent at both step sizes. This share is at least 90 percent for every active space from six to twelve qubits and every Trotter order. In 11 percent of all series the error falls by more than an order of magnitude below an earlier peak. The deepest oscillations occur at first order on six qubits, where the error typically falls by a factor of seven below its earlier peak.
	
	Note that this oscillatory behaviour is not reflected in commutator bounds ~\cite{childs2021}, which is a linear function of $T$ at fixed $\delta t$. Table~\ref{tab:fit-summary} measures the gap between thee commutator bound and the observed error.
	
	\section{Trotter error from perturbation theory}
	\label{sec:theory}
	
	We derive an approximate expression for the Trotter state error using perturbation theory. We write $H=\sum_{j=1}^{J}H_j$, with $H_j=c_jP_j$, where $P_j$ are Pauli strings, $c_j$ are real coefficients, and the index $j$ follows the order in which the circuit applies the terms. The derivation has three steps. First, we rewrite the product formula as exact evolution under an effective Hamiltonian. We then treat the difference between this Hamiltonian and $H$ using time-dependent perturbation theory. Finally, we evaluate the leading term in the eigenbasis of $H$. We present each step explicitly because the approximations determine the regime in which the result is reliable and motivate the curve-fitting Ansatz used later.
	
	\subsection{The effective Hamiltonian of a product formula}
	\label{sec:theory-heff}
	
	One step of the first-order product formula, with $H_1$ acting first, is
	\begin{equation}
		S_1(\delta t)=e^{-i\delta t H_J}\cdots e^{-i\delta t H_2}\,e^{-i\delta t H_1}.
		\label{eq:s1}
	\end{equation}
	Products of exponentials are combined with the Baker--Campbell--Hausdorff (BCH) formula,
	\begin{equation}
		\begin{split}
			e^{X}e^{Y}=\exp\Bigl(&X+Y+\tfrac12[X,Y]\\
			&+\tfrac1{12}\bigl([X,[X,Y]]+[Y,[Y,X]]\bigr)+\cdots\Bigr),
		\end{split}
		\label{eq:bch}
	\end{equation}
	where every omitted term is a nested commutator of four or more factors. For two terms, with $X=-i\delta tH_2$ and $Y=-i\delta tH_1$, the first commutator is $\tfrac12[X,Y]=-\tfrac{\delta t^2}{2}[H_2,H_1]$, so
	\begin{equation}
		\begin{split}
			e^{-i\delta tH_2}e^{-i\delta tH_1}
			={}&\exp\Bigl(-i\delta t\bigl(H_1+H_2+\tfrac{i\delta t}{2}[H_1,H_2]\bigr)\\
			&+O(\delta t^3)\Bigr).
		\end{split}
	\end{equation}
	The general case follows by induction. Suppose the first $j-1$ factors combine to $\exp\bigl(-i\delta t(Q_{j-1}+\delta t\,R_{j-1})+O(\delta t^3)\bigr)$, where $Q_{j-1}=\sum_{k<j}H_k$ is the running prefix and $R_{j-1}=\tfrac{i}{2}\sum_{k<l<j}[H_k,H_l]$. Multiplying on the left by $e^{-i\delta tH_j}$ adds $\tfrac12[-i\delta tH_j,-i\delta tQ_{j-1}]=-i\delta t\cdot\tfrac{i\delta t}{2}[Q_{j-1},H_j]$ at order $\delta t^2$, which is exactly the increment from $R_{j-1}$ to $R_j$. Commutators involving $R_{j-1}$ start at order $\delta t^3$. After all $J$ factors,
	\begin{equation}
		\begin{gathered}
			S_1(\delta t)=\exp\bigl(-i\delta t\,(H+\delta t\,V)+O(\delta t^3)\bigr),\\
			V=\frac{i}{2}\sum_{k<l}[H_k,H_l]=\frac{i}{2}\sum_{k<l}c_kc_l\,[P_k,P_l].
		\end{gathered}
		\label{eq:vdef}
	\end{equation}
	The sign of $V$ depends on the term ordering. For that reason, $V$ must be built in the order the circuit actually uses, which here is ascending in coefficient magnitude $|c_j|$, with lexicographic Pauli-string tie-breaking. For a product formula of order $p$, the same construction leaves an error of order $\delta t^{\,p+1}$ in the exponent, so $S_p(\delta t)=\exp\bigl(-i\delta t(H+\delta t^{\,p}V_p)+O(\delta t^{\,p+2})\bigr)$. Here $V_p$ is a linear combination of nested commutators of $p+1$ terms, the same commutators that enter the bound of Childs \textit{et al.}~\cite{childs2021}, and $V_1=V$.
	
	The key property of this form is that every step applies the same operator. The $r$ steps therefore combine without any further approximation:
	\begin{equation}
		\begin{gathered}
			S_p(\delta t)^{r}=\exp\bigl(-iT\,H_{\mathrm{eff}}\bigr), \qquad T=r\delta t,\\
			H_{\mathrm{eff}}=H+\delta t^{\,p}V_p+O(\delta t^{\,p+1}).
		\end{gathered}
		\label{eq:heff}
	\end{equation}
	Here, $H_{\mathrm{eff}}$ is defined as $(i/\delta t)\log S_p(\delta t)$ on the principal branch. The expansion is valid for sufficiently small $\delta t$. A sufficient condition for convergence of the BCH series is that $\delta t\sum_j\lVert H_j\rVert=\delta t\sum_j|c_j|$ be sufficiently small. The Trotterized circuit is therefore exact evolution for the full time $T$ under a slightly perturbed Hamiltonian, an effective-Hamiltonian picture also used in Refs.~\cite{YiCrosson2022,maxwell2026}. No separate stepwise-error accumulation argument is required.
	
	\subsection{First-order perturbation with the Duhamel formula}
	\label{sec:theory-dyson}
	
	Write $\eta=\delta t^{\,p}$ and, for brevity, $V$ for $V_p$, so that $H_{\mathrm{eff}}=H+\eta V+O(\delta t^{\,p+1})$. The Trotterized and exact evolutions are compared with the Duhamel formula,
	\begin{equation}
		e^{B}-e^{A}=-e^{A}\int_0^1 e^{-sA}\,(A-B)\,e^{sB}\,ds,
		\label{eq:duhamel}
	\end{equation}
	with $A=-iHT$ and $B=-iH_{\mathrm{eff}}T$. Expanding to leading order in $\delta t$ gives
	\begin{equation}
		\begin{split}
			S_p(\delta t)^r-e^{-iHT}={}&-i\eta\,e^{-iHT}\int_0^T V_I(s)\,ds\\
			&+O\bigl(T\delta t^{\,p+1}\bigr)+O\bigl(T^2\delta t^{\,2p}\bigr),
		\end{split}
		\label{eq:dyson}
	\end{equation}
	where $V_I(s)=e^{iHs}\,V\,e^{-iHs}$. The first remainder comes from the higher-order terms of $H_{\mathrm{eff}}$ and the second from the next order of the expansion. We now assume that both remainder terms are negligible. This assumption is not rigorous, and Section~\ref{sec:validation} tests it against exact simulation. Since $e^{-iHT}$ is unitary it drops out of the norm, and the state error of Equation~\eqref{eq:state_error} becomes
	\begin{equation}
		\epsilon(\delta t,T)\approx\delta t^{\,p}\,\Bigl\lVert\int_0^T V_I(s)\,ds\,\ket{\psi_0}\Bigr\rVert .
		\label{eq:eps-first}
	\end{equation}
	Degenerate and near-degenerate pairs are handled by the time integral itself, as the next step shows.
	
	\subsection{Evaluation in the eigenbasis}
	\label{sec:theory-eigen}
	
	Writing $H\ket{E_n}=E_n\ket{E_n}$, $\Delta_{nm}=E_n-E_m$, $V_{nm}=\bra{E_n}V\ket{E_m}$ and $a_m=\braket{E_m|\psi_0}$, each component of the integrand is $\bra{E_n}V_I(s)\ket{\psi_0}=\sum_m e^{i\Delta_{nm}s}\,V_{nm}a_m$. The time integral acts on each pair through the kernel
	\begin{equation}
		K_{nm}(T)=\int_0^T e^{i\Delta_{nm}s}\,ds=
		\begin{cases}
			T, & \Delta_{nm}=0,\\[0.3em]
			\dfrac{e^{i\Delta_{nm}T}-1}{i\Delta_{nm}}, & \Delta_{nm}\neq0.
		\end{cases}
		\label{eq:kernel}
	\end{equation}
	Squaring the norm in Equation~\eqref{eq:eps-first} as a sum over $n$ then gives
	\begin{equation}
		\begin{split}
			\epsilon^2(\delta t,T)\approx\delta t^{\,2p}\sum_n\Biggl|&\sum_{m:\,\Delta_{nm}=0}T\,V_{nm}a_m\\
			&-i\!\!\sum_{m:\,\Delta_{nm}\neq0}\frac{e^{i\Delta_{nm}T}-1}{\Delta_{nm}}\,V_{nm}a_m\Biggr|^2 .
		\end{split}
		\label{eq:pt-error}
	\end{equation}
	The approximation neglects corrections of order $T\delta t^{\,p+1}$ and $T^2\delta t^{\,2p}$ in the state-vector error amplitude. Since $|e^{i\Delta T}-1|=2|\sin(\Delta T/2)|$, the kernel satisfies $|K_{nm}(T)|\le\min\bigl(T,\,2/|\Delta_{nm}|\bigr)$. A pair whose gap satisfies $|\Delta_{nm}|\ll 1/T$ behaves as if it were degenerate. Once $T$ becomes comparable to $1/|\Delta_{nm}|$, its contribution no longer grows linearly and instead becomes oscillatory.
	
	Equation~\eqref{eq:pt-error} identifies three quantities that together determine the behavior of the error:
	\begin{itemize}
		\item the overlap $a_m$ between the initial state and each eigenvector,
		\item the coupling $V_{nm}$ between eigenvectors induced by the leading Trotter correction,
		\item the energy gap $\Delta_{nm}$ between the coupled eigenvectors.
	\end{itemize}
	
	The two sums behave very differently in $T$. Terms within a degenerate eigenspace contribute an amplitude linear in $T$, and hence a contribution to $\epsilon^2$ that grows quadratically. Terms outside a degenerate eigenspace contribute bounded oscillations at Bohr frequencies $|\Delta_{nm}|$, and the cross terms between the two sums give oscillations whose amplitude grows linearly in $T$.

	\begin{figure*}[t!]
		\centering
		\includegraphics[width=\linewidth]{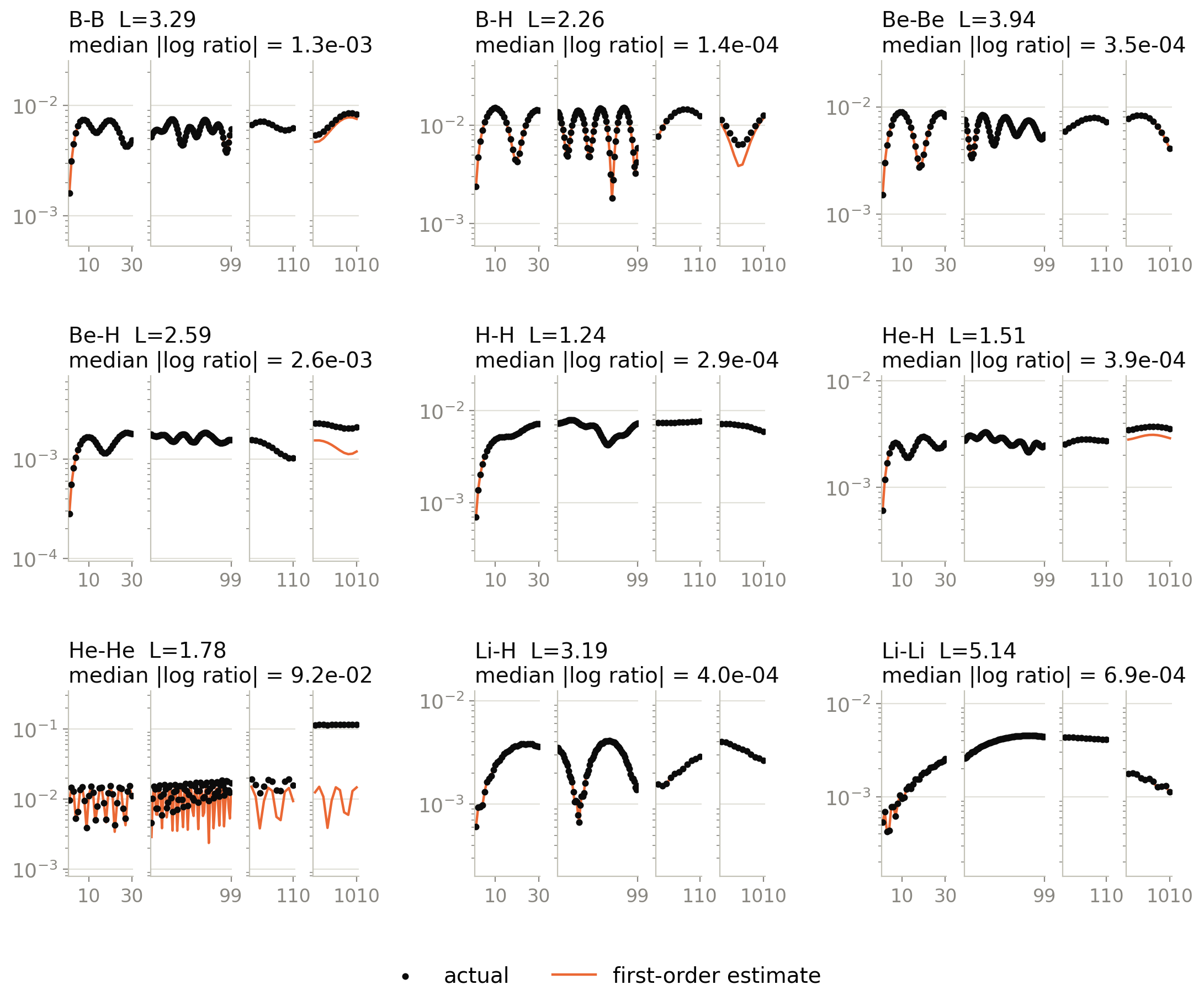}
		\caption{Simulated state error (points) against the first-order estimate of Equation~\eqref{eq:pt-error} (line), at ten qubits, using the first-order product formula with $\delta t=0.5$, for one randomly selected bond length per molecule. Each panel is broken into the four time ranges the data occupy. Panel annotations give the median absolute logarithmic ratio of Equation~\eqref{eq:log-ratio} between estimate and simulation. In every series, the approximation closely follows the simulated error at small $T$. At large $T$ it departs from the data when higher-order terms are significant, as in the Be-H and He-He series shown here.}
		\label{fig:approx-grid}
	\end{figure*}
	
	\subsection{Computing the correction operator}
	\label{sec:theory-compute}
	
	We evaluate $V$ from Equation~\eqref{eq:vdef}, with the terms in ascending order of coefficient magnitude $|c_j|$, and rotate it into the eigenbasis of $H$ with the unitary that diagonalizes $H$.
	
	Evaluated directly, Equation~\eqref{eq:vdef} requires one dense commutator evaluation per pair of terms, which is quadratic in the number of Hamiltonian terms and dominates the calculation for the larger active spaces. We instead accumulate a running prefix $Q_j=\sum_{k\le j}c_kP_k$ and use
	\begin{equation}
		V=\frac{i}{2}\sum_j\bigl[Q_{j-1},\,c_jP_j\bigr],
		\label{eq:vprefix}
	\end{equation}
	which is algebraically identical but costs one dense update per term rather than per pair, and so is linear in the term count. We verified that the two constructions agree to double-precision accuracy, with a relative difference of order $10^{-15}$. For a test matrix whose norm is of order $10^{-3}$, this corresponds to an absolute difference below $10^{-18}$. We also checked a single Trotter step against $\exp\bigl(-i\delta t(H+\delta t V)\bigr)$, recovering the expected residual of order $\delta t^3$.
	
	Terms with overlap $|a_m|<10^{-10}$ are dropped from the inner sums of Equation~\eqref{eq:pt-error}. For the split between the two sums, pairs with $|\Delta_{nm}|<10^{-8}$ are treated as numerically degenerate.
	
	The operator in Equation~\eqref{eq:vdef} is the $p=1$ expression, so every perturbative result in this paper is a first-order result. Evaluating Equation~\eqref{eq:pt-error} also requires every eigenvector of $H$, so it is not itself a scalable predictor. It explains the error on systems we can already diagonalize rather than predicting it on systems we cannot, which is precisely what motivates the models in Section~\ref{sec:fitting}. These conditions apply throughout and are not repeated later.

	\section{Validating the first-order approximation}
	\label{sec:validation}
	
	The perturbative validation in this section uses the subset for which Equation~\eqref{eq:pt-error} applies and full diagonalization is affordable: 150 ten-qubit Hamiltonians simulated with the first-order product formula at step sizes $\delta t=0.5$ and $1.0$, producing about 36{,}000 state-error values.

	\subsection{Error metrics}
	\label{sec:metrics}
	
	Every comparison in this paper is between a reference state error $\epsilon$, obtained by exact simulation through Equation~\eqref{eq:state_error}, and an estimate $\hat\epsilon$ of it. In Sections~\ref{sec:validation} and~\ref{sec:vanalysis} the estimate is the first-order expression of Equation~\eqref{eq:pt-error}, written $\epsilon_{\mathrm{PT}}$. In Section~\ref{sec:fitting} it is a fitted curve. Three metrics are used.
	
	The relative error for one simulated state error at one evolution time is
	\begin{equation}
		e_{\mathrm{rel}}=\frac{|\hat\epsilon-\epsilon|}{\epsilon}.
		\label{eq:rel-err}
	\end{equation}
	We report its median over a set of rows, and the fraction of rows with $e_{\mathrm{rel}}<0.1$, which we call the fraction within ten percent.
	
	The absolute logarithmic ratio of a single row is
	\begin{equation}
		\rho=\bigl|\log_{10}(\hat\epsilon/\epsilon)\bigr|.
		\label{eq:log-ratio}
	\end{equation}
	It assigns the same value to an overestimate and an underestimate by the same multiplicative factor, and for small errors $\rho\approx e_{\mathrm{rel}}/\ln 10$. Figures report its median over rows.
	
	The $\log_{10}$ mean squared error of one series over a window of $N_T$ evolution times $T_1,\dots,T_{N_T}$ is
	\begin{equation}
		\mathrm{MSE}_{\log}=\frac{1}{N_T}\sum_{q=1}^{N_T}\Bigl[\log_{10}\frac{\hat\epsilon(T_q)}{\epsilon(T_q)}\Bigr]^2.
		\label{eq:log-mse}
	\end{equation}
	For curve fits, it is computed separately on each held-out time window and reported as a median over series, and figure panels label it log-MSE. For fitted curves, log-MSE is evaluated only at times with positive predictions; nonpositive predictions are reported separately. A value $\mu$ corresponds to a typical multiplicative error of $10^{\sqrt{\mu}}$, so $\mu=0.003$ is a typical error of about 13 percent.
	
	\subsection{Accuracy of the estimate}
	\label{sec:accuracy}
	
	Figure~\ref{fig:approx-grid} compares the simulated error against Equation~\eqref{eq:pt-error} for all nine molecules across every time range in the dataset. For eight of the nine displayed series, the median absolute logarithmic ratio over the sampled times lies between $1.4\times10^{-4}$ and $2.6\times10^{-3}$, without fitted parameters, although discrepancies become visible at long times in some systems, such as Be-H. These statistics describe the displayed series, rather than necessarily all geometries of each molecule. He-He is the single exception, at $9.2\times10^{-2}$, and the panel shows why. Its estimate is out of phase with the simulation rather than merely offset in magnitude. Further research is necessary to determine why higher-order perturbations are more significant in He-He than in the other molecules in the dataset.
	
	Table~\ref{tab:accuracy-dt} aggregates the comparison by step size over the validation slice. The median relative error stays below one percent at both step sizes. Table~\ref{tab:accuracy-band} resolves the same comparison by time range. Accuracy falls as $T$ grows, but it falls considerably faster at the larger step size. At $\delta t=1.0$ the fraction of rows within ten percent drops from 97.1 percent at $T=1$ to $20$ to 39.5 percent in the far window, while at $\delta t=0.5$ it drops from 99.4 percent to 60.5 percent. This trend is consistent with higher-order corrections omitted from Equation~\eqref{eq:pt-error}, whose relative importance generally increases with the step size and evolution time. We simulated data for $\delta t\in\{0.125,0.25\}$ at ten qubits and confirmed that the approximation improves as the step size shrinks, even in the $T=1000$ to $1010$ range. There, the fraction of rows within ten percent of the simulated error rises from 60.5 percent at $\delta t=0.5$ to 82.4 percent at $\delta t=0.25$ and 90.8 percent at $\delta t=0.125$.
	
	\begin{table}[tbp]
		\centering
		\caption{Accuracy of Equation~\eqref{eq:pt-error} by step size, over the ten-qubit first-order validation slice.}
		\label{tab:accuracy-dt}
		\begin{tabular}{lrr}
			\toprule
			$\delta t$ & median relative error & within 10\% \\
			\midrule
			0.5 & 0.23\% & 91.7\% \\
			1.0 & 0.65\% & 87.9\% \\
			\bottomrule
		\end{tabular}
	\end{table}
	\begin{table}[tbp]
		\centering
		\caption{Fraction of rows for which Equation~\eqref{eq:pt-error} lies within ten percent of the simulated error, resolved by evolution time and step size.}
		\label{tab:accuracy-band}
		\begin{tabular}{lrr}
			\toprule
			Evolution time & $\delta t=0.5$ & $\delta t=1.0$ \\
			\midrule
			1--20       & 99.4\% & 97.1\% \\
			21--30      & 97.9\% & 92.6\% \\
			31--99      & 93.5\% & 91.8\% \\
			100--110    & 92.1\% & 91.3\% \\
			1000--1010  & 60.5\% & 39.5\% \\
			\bottomrule
		\end{tabular}
	\end{table}
	
\begin{figure*}[tbp]
		\centering
		\includegraphics[width=\linewidth]{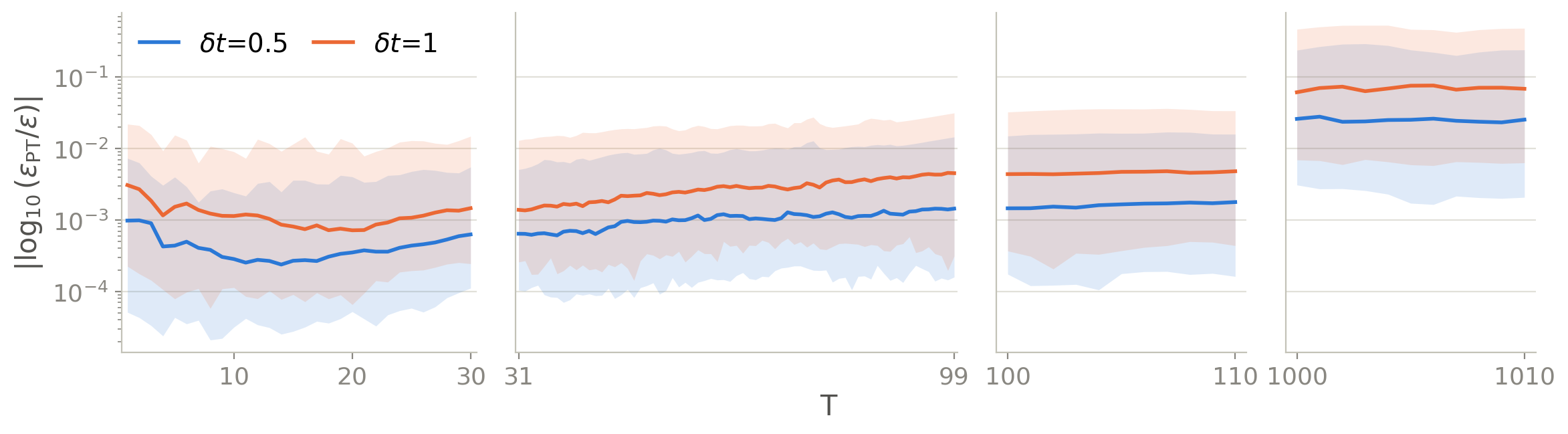}
		\caption{Absolute logarithmic ratio $\rho$ of Equation~\eqref{eq:log-ratio} between the estimate of Equation~\eqref{eq:pt-error} and the simulated error, against evolution time, pooled over all Hamiltonians, bond lengths and bases. Lines are medians and bands span the tenth to ninetieth percentiles. All four time windows share one vertical scale. Nothing is drawn across a time range that was never simulated.}
		\label{fig:error-vs-T}
	\end{figure*}

	Figure~\ref{fig:error-vs-T} shows the same degradation pooled over every Hamiltonian and bond length in the validation slice. All four time windows share a single vertical scale, so the rise in median error between the shortest window and the far window is a genuine increase rather than an artifact of rescaled axes. The ten-to-ninety percent bands overlap heavily across step sizes, so $\delta t$ mainly shifts the typical error rather than changing its spread.
	
	Appendix~\ref{app:by-molecule} resolves accuracy by molecule and bond length, and establishes that the He-He behavior seen in Figure~\ref{fig:approx-grid} is not an artifact of the one geometry shown there.
	
	\section{The correction operator and the origin of the oscillation}
	\label{sec:vanalysis}
	
	Perturbation theory reproduces the error accurately enough to serve as a useful approximation. In this section, we dissect Equation~\eqref{eq:pt-error} to ask which eigenstates are responsible for the oscillations, and why each oscillation takes the particular shape it does.
	
	\subsection{Which eigenstates oscillate}
	\label{sec:which-states}
	
	We begin by applying Equation~\eqref{eq:pt-error} to individual energy eigenstates as initial states, focusing on the lowest-energy eigenvectors. Setting $\ket{\psi_0}=\ket{E_q}$ gives $a_m=\delta_{mq}$, so Equation~\eqref{eq:pt-error} depends on the single column $V_{nq}$ of the correction operator. By Hermiticity, $|V_{nq}|=|V_{qn}|$.
	
\begin{figure*}[tbp]
		\centering
		\includegraphics[width=\linewidth]{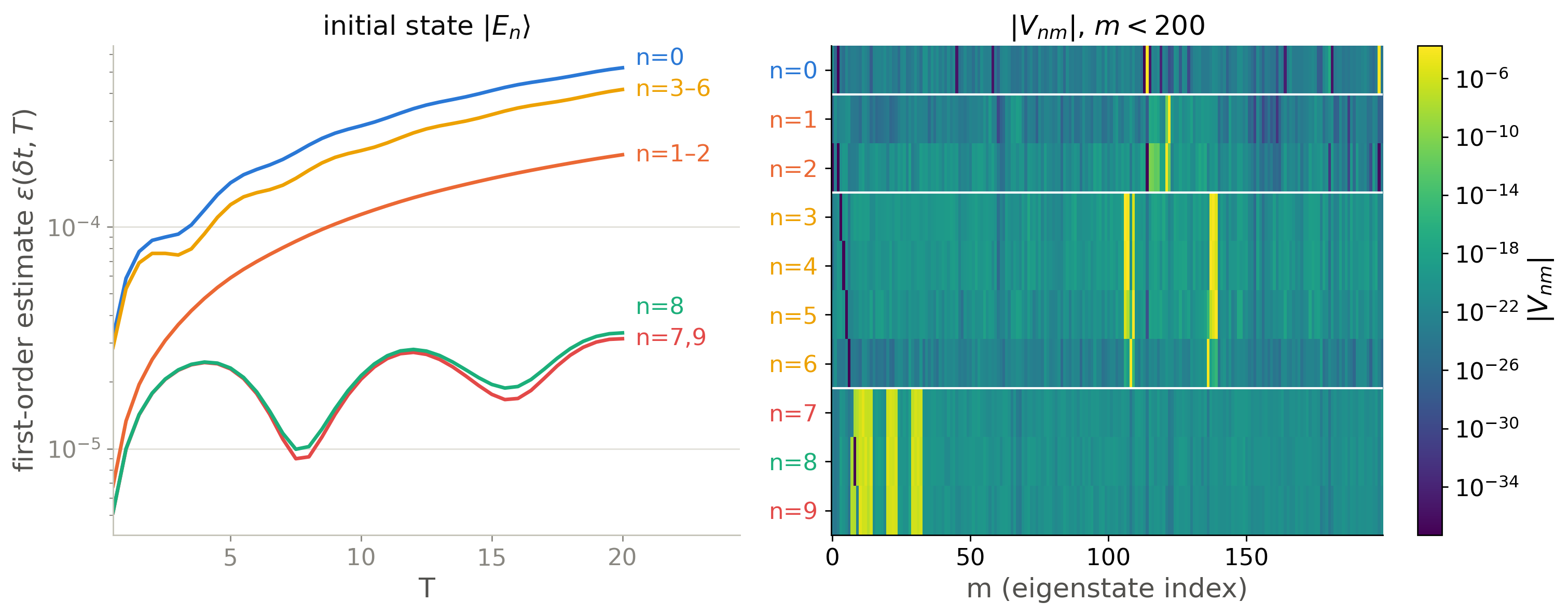}
		\caption{Li-Li at ten qubits. Left, the error predicted by Equation~\eqref{eq:pt-error} against evolution time when the initial state is taken to be each of the ten lowest eigenstates in turn. States 0 to 6 grow monotonically, while states 7 to 9 oscillate with a minimum near $T=8$. Curves that coincide are drawn once and labeled with every state they represent. Right, the magnitude of the coupling $|V_{nm}|$ for those same ten rows against $m<200$, on a logarithmic color scale, with each row label colored to match its curve. The oscillating rows show strong couplings to low-lying states, while several monotonically growing rows show strong couplings to higher-index states.}
		\label{fig:vdist}
	\end{figure*}

	Figure~\ref{fig:vdist} does this for the ten lowest eigenstates of a Li-Li Hamiltonian at ten qubits. Intuitively, an oscillation arises when the Trotter correction transfers amplitude from $\ket{E_n}$ to a state $\ket{E_m}$ with a large coupling $V_{nm}$ and a small gap $\Delta_{nm}$, and the two components then dephase at the Bohr frequency $\Delta_{nm}$. By isolating individual eigenstates and computing their couplings to every other eigenstate, we can clearly see both behaviors. States 0 through 6 produce an error that grows monotonically over the plotted window. States 7, 8, and 9 produce a pronounced oscillation. The right panel presents the coupling of each eigenvector, which shows how the couplings differ between the two behaviors. 
	
	Recall from Equation~\eqref{eq:pt-error} that, for a strongly coupled pair of eigenstates, the oscillation amplitude scales as $|V_{nm}|/|\Delta_{nm}|$ and its frequency is $|\Delta_{nm}|$. In eigenstates 0 to 2 we see weak coupling with a large number of eigenvectors. States 3 to 6 show strong couplings to higher-index eigenstates within the plotted range, whereas states 7 to 9 show strong couplings to low-lying states, consistent with their pronounced oscillation. The monotonic growth of states 0 to 6 is an observation over the displayed window.
	
	\subsection{The exact oscillation spectrum}
	\label{sec:spectrum}
	
	For the first-order product formula and Hamiltonians that are sufficiently small to be solved exactly, the spectrum of the first-order perturbative error can be obtained in closed form. Throughout this subsection, $\epsilon$ denotes the first-order perturbative estimate $\epsilon_{\mathrm{PT}}$. Expanding the squared modulus in Equation~\eqref{eq:pt-error} and collecting terms by frequency gives
	\begin{equation}
		\begin{split}
			\frac{\epsilon^2(T)}{\delta t^{\,2}}
			={}& AT^2+bT+\kappa
			+\sum_k 2\,\mathrm{Re}\bigl(z_k e^{i\omega_kT}\bigr)\\
			&+T\sum_k 2\,\mathrm{Re}\bigl(z'_k e^{i\omega'_kT}\bigr).
		\end{split}
		\label{eq:spectrum}
	\end{equation}
	Every frequency is a gap between two energy levels of $H$. The bounded oscillations have amplitude $2|z_k|$, and the remaining oscillations have amplitude $2T|z'_k|$, which grows linearly in $T$. Appendix~\ref{app:spectrum} derives this expression and gives every coefficient in terms of $V_{nm}$, $a_m$ and $\Delta_{nm}$. Equation~\eqref{eq:spectrum} is an exact decomposition of the first-order perturbative estimate and involves no fitting or spectral truncation. It agrees with a direct computation of Equation~\eqref{eq:pt-error} to relative precision $10^{-10}$.
	
	\begin{figure*}[tbp]
		\centering
		\includegraphics[width=\linewidth]{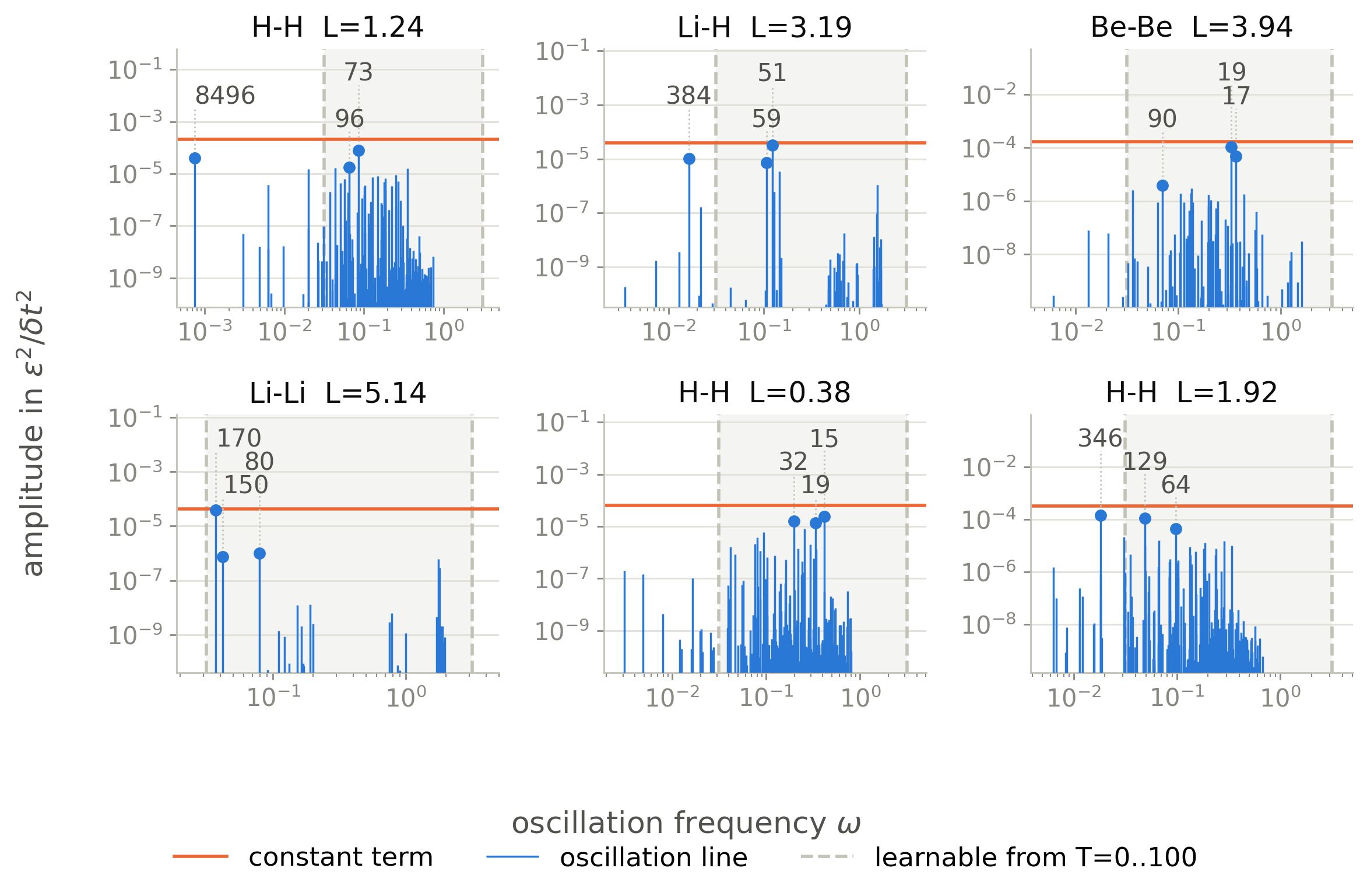}
		\caption{Line spectrum of Equation~\eqref{eq:spectrum} for six Hamiltonians at ten qubits and first order, starting from the Hartree--Fock state. Amplitude in units of $\epsilon^2/\delta t^{\,2}$ against frequency, both logarithmic, with the constant term $\kappa$ drawn as a horizontal line. The two dashed lines and the shading between them mark the band of frequencies learnable from unit-spaced data on $T=0$ to $100$. The lower edge $\omega=\pi/100$ places half a period inside that window and is the frequency floor of the fits in Section~\ref{sec:fitting}. The upper edge is the Nyquist frequency $\omega=\pi$ of the integer time grid. The three strongest lines in each panel are labeled by period $2\pi/\omega$.}
		\label{fig:spectrum}
	\end{figure*}
	
	With errors recorded at every integer $T$ from 1 to 100, we treat $\pi/100\le\omega\le\pi$ as the learnable frequency band. The upper limit $\omega=\pi$ is the Nyquist frequency of the integer time grid. Frequencies below $\pi/100$ are present in the sampled data but do not complete half a period within the observed window, so their frequencies cannot be determined reliably. Figure~\ref{fig:spectrum} shows the spectra we calculate for six ten-qubit Hamiltonians at first order, starting from the Hartree--Fock state. In these six Hamiltonians every line lies below the upper limit, so the integer time grid does not alias any line. In several of the six systems, the strongest oscillation does not complete two full cycles within the training window of Section~\ref{sec:fitting}. The periods of the strongest line in each system range from 15 to 346. This limits in advance how well a fit can determine their frequency.
	
	Interestingly, the spectrum is dominated by a small number of lines. Across these systems the strongest line carries an amplitude between 0.37 and 0.94 of the constant term $\kappa$. The deep minima are produced by the dominant influence of individual oscillations. A constant plus one oscillation of equal amplitude collapses, for a suitable phase $\varphi$, to
	\begin{equation}
		\frac{\epsilon^2(T)}{\delta t^{\,2}}
		=2\kappa\,\sin^2\!\Bigl(\frac{\omega T}{2}+\frac{\varphi}{2}\Bigr),
		\label{eq:sin2-limit}
	\end{equation}
	a squared sinusoid that touches zero at its minima. The systems here approach that limit without quite reaching it, which is why $\epsilon^2$ falls by more than an order of magnitude at its minima without vanishing, and why a squared sinusoid fits the data so effectively in Section~\ref{sec:fitting}.
	
	\section{Fitting theory-inspired Ans\"atze}
	\label{sec:fitting}
	
	Section~\ref{sec:spectrum} established that the perturbative error is a constant plus a sum of bounded oscillations, with a quadratic envelope that is present in general but vanishes at first order under the conditions stated in Appendix~\ref{app:ansatz-real}. Classically computing these exact oscillations requires exactly solving our system, which means that it will not be a viable approach when analyzing Hamiltonians that are classically hard. In this section, we ask whether a much simpler Ansatz function, fitted to short-time error data alone, can capture a useful amount of the oscillating behavior without diagonalizing the Hamiltonian. If this is true, then a handful of fitted parameters describes the observed oscillation at large  $T$, and we can ask how much tighter such a description is than the commutator bounds. For this exercise, we fit two Ans\"atze. The first is taken directly from Equation~\eqref{eq:spectrum}. The second is a simplified Ansatz that mirrors Equations~\eqref{eq:pt-error} and~\eqref{eq:spectrum} and is motivated by an upper bound on the error.
	
	\subsection{The real form of the exact spectrum}
	\label{sec:fit-real}
	
	The first Ansatz keeps $K$ frequencies of Equation~\eqref{eq:spectrum}. Because our Hamiltonians and initial states are real, the linear term vanishes and the oscillations reduce to cosines and $T$-weighted sines. Requiring $\epsilon(0)=0$ then gives
	\begin{equation}
		\epsilon^2\approx AT^2+\sum_{k=1}^{K}\alpha_k(\cos\omega_kT-1)+T\sum_{k=1}^{K}\beta_k\sin\omega_kT,
		\label{eq:e19-fit}
	\end{equation}
	with $A\ge0$. We call this the real form of Equation~\eqref{eq:spectrum} and derive it in Appendix~\ref{app:ansatz-real}.
	
	We fit the real form to $\epsilon^2$ with a mean squared error loss and a ridge penalty on the oscillation amplitudes. Frequencies are restricted to $\pi/\mathrm{span}\le\omega_k\le\pi$, where $\mathrm{span}$ is the largest training time ($20$ or $100$). The upper limit is the Nyquist frequency, and the lower limit stops a very slow oscillation from imitating the quadratic envelope. Appendix~\ref{app:ansatz-fitting} describes the fitting procedure in full.
	
	\subsection{The fit window governs extrapolation}
	\label{sec:fit-window}
	
\begin{figure*}[tbp]
		\centering
		\includegraphics[width=\linewidth]{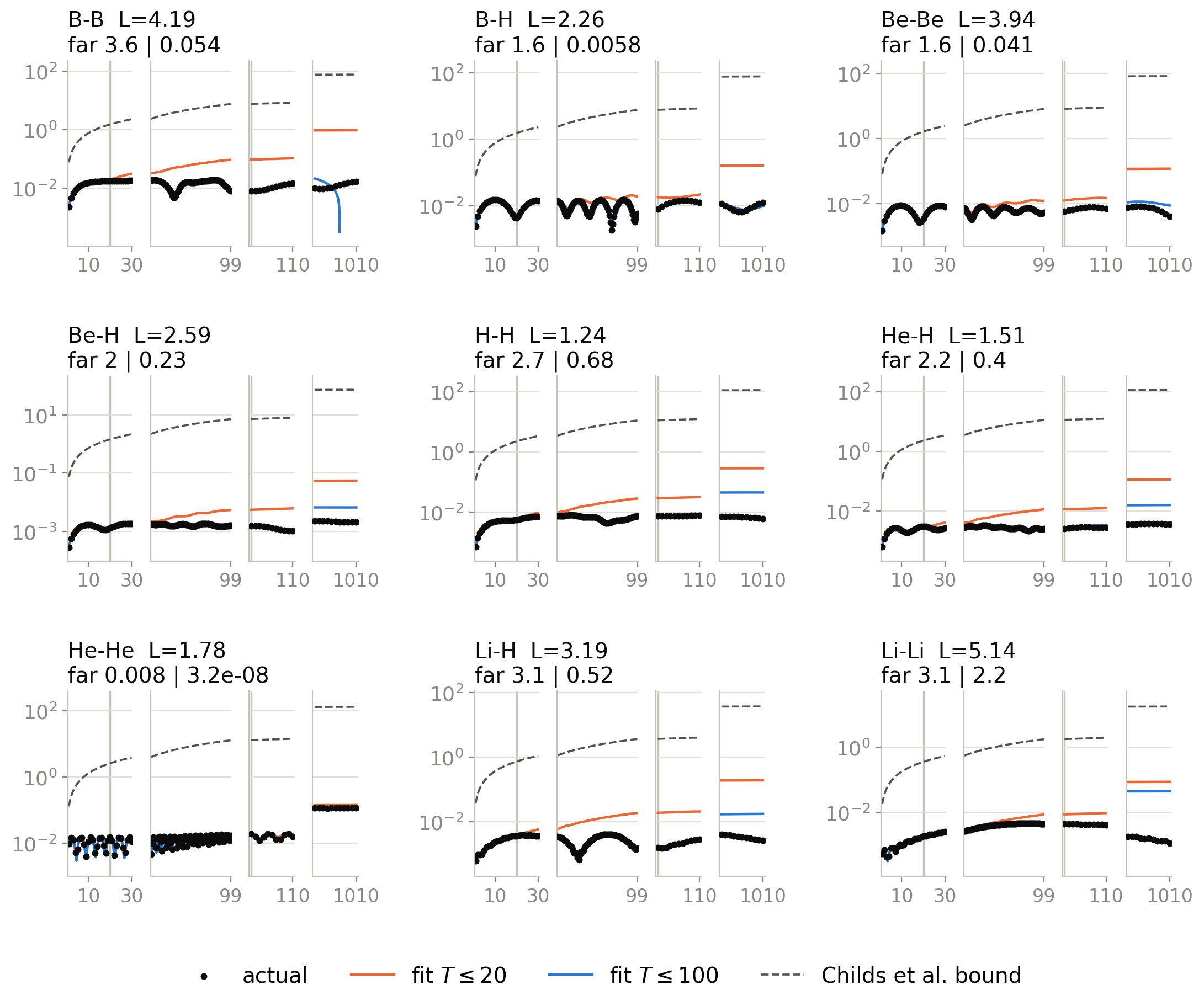}
		\caption{The real form of Equation~\eqref{eq:e19-fit} with $K=10$, fitted to $\epsilon^2$ on $T\le20$ (orange) and on $T\le100$ (blue), for nine systems at ten qubits, first order and $\delta t=0.5$. The dashed line is the commutator bound, and the vertical lines mark the ends of the two training windows. Within its window each fit is essentially exact. Beyond $T=20$ the quadratic envelope of the short-window fit continues to climb while the simulated error flattens, so on eight of the nine panels it lies above the data by an order of magnitude or more in the far window. The long-window fit follows the oscillation through $T=110$ and lands closer to the data in the far window. Both stay two decades or more below the commutator bound. Panel titles give the log-MSE of Equation~\eqref{eq:log-mse} on the held-out window $T=1000$ to $1010$ for the $T\le20$ and $T\le100$ fits, in that order.}
		\label{fig:fit-real}
	\end{figure*}

	Figure~\ref{fig:fit-real} shows the real form of Equation~\eqref{eq:e19-fit} on nine systems, fitted with ten terms to the same target on two training windows that differ only in where they end, $T\le20$ and $T\le100$. 
	
	
	We see a consistent pattern where the fitted Ansatz overshoots the simulated state errors in the held-out range. This is due to a degeneracy between multiple parameters in Equation~\eqref{eq:e19-fit} over a limited range of training data. When $\omega T\ll1$ over the training window, a cosine contribution is approximately quadratic and can be difficult to distinguish from $AT^2$. As a result, the model consistently overpredicts $A$, which results in an overestimation of the error in the held-out range. This issue will persist unless enough training data, and oscillating terms, are used to capture the lowest significant frequency.
	
	This is the boundary the frequency floor $\omega_k\ge\pi/\mathrm{span}$ is set at, since that condition is exactly the requirement that a term turn over within the window. The floor is therefore doing what it was designed to do, admitting only oscillations the window can resolve as oscillations. The difficulty is that the excluded lines are physically present. On twenty points the floor cuts everything with a period longer than 40, while the periods of the strongest lines in Section~\ref{sec:spectrum} run from 15 to 346, so for several systems the strongest line in the exact spectrum lies below the floor. Its amplitude has nowhere to go except into $A$.
	
	The fit consequently absorbs genuine low-frequency oscillation into the quadratic term and overestimates $A$. Because that misattribution reproduces the training data almost exactly, nothing in the residual reveals it. Outside the window the two part company. The true contribution turns over and remains bounded, as any oscillation does, while $AT^2$ grows without limit. The far-window overshoot is the accumulated difference between a term that stopped growing and an envelope that did not, which is why the miss grows with $T$ and why it is one-directional rather than noisy.
	
	Lengthening the training window reduces this ambiguity by letting the slow lines turn over inside it, at which point they are no longer approximately quadratic and the fit can better separate them from the envelope. The far-window error grows steeply with system size under both windows.
	
	\subsection{Overestimates, underestimates and negative predictions}
	\label{sec:fit-real-sign}
	
	The predictions made by our Ansatz are often orders of magnitude closer to the simulated error than the commutator bound, but they lack the guarantee provided by a rigorous bound. In practice, a bound is more useful than an estimate that can lie above or below the true error. An algorithm designed to tolerate an error no greater than the bound still succeeds when the true error is smaller. The commutator bound provides this guarantee, while our curve-fitting approach does not. Additionally, the Ansatz of Equation~\eqref{eq:e19-fit} can predict negative values of $\epsilon^2$.
	
	At first order the real form overestimates the simulated error at most far-window points. At six qubits, both windows fit the series almost exactly, with roughly 22 to 41 percent of far-window estimates lying below the simulated error. At orders two and four the monotonic term plays a more significant role in the error, resulting in fewer overestimates. Pooled over qubit counts, the real form underestimates the simulated error, counting nonpositive predictions, at 24 and 44 percent of far-window points at order two, and 46 and 56 percent at order four, for the short and long windows respectively.
	
	Unlike the overestimates and underestimates, a negative prediction cannot be read as an error estimate at all. Because the cosine amplitudes $\alpha_k$ and the sines carry either sign, the real form can reach zero or below, which happens somewhere in the far window on 9 to 17 percent of series fitted on $T\le20$ and 2 to 6 percent fitted on $T\le100$, depending on qubit count. It is most common at order four, where 26 percent of short-window fits reach zero. Such a prediction is unusable as an estimate of $\epsilon$ at those times, so the real form cannot be read as a bound even where it mostly lies above the data. Weighting underestimates more heavily in the loss does not remove these underestimates, as Appendix~\ref{app:asym} shows.
	
	\begin{figure*}[tbp]
		\centering
		\includegraphics[width=\linewidth]{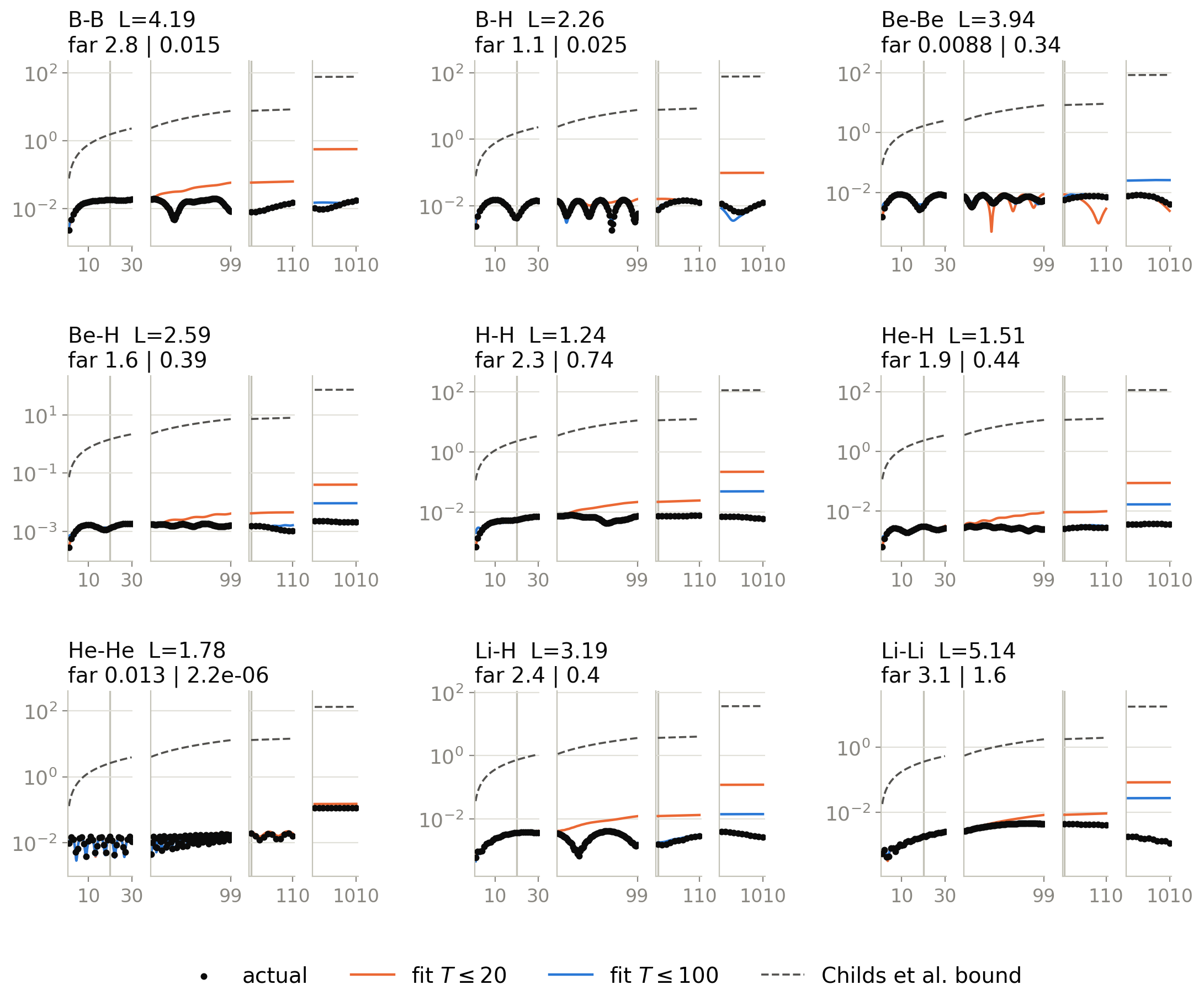}
		\caption{Equation~\eqref{eq:revised} with $K=10$, fitted to $\epsilon^2$ on $T\le20$ (orange) and on $T\le100$ (blue), for the nine systems of Figure~\ref{fig:fit-real}. The dashed line is the commutator bound, and the vertical lines mark the ends of the two training windows. As for the real form, the short-window fit lies well above the data in the far window on most panels and the long-window fit lies closer to it, and both stay far below the commutator bound. Because every term is nonnegative, neither fit ever becomes negative. Panel titles as in Figure~\ref{fig:fit-real}.}
		\label{fig:fit-bound}
	\end{figure*}
	
	\subsection{An Ansatz inspired by the triangle inequality}
	\label{sec:fit-bound}
	
	An ideal model would achieve a tight fit to the true state error while overshooting it most of the time. In pursuit of this goal, we tested another Ansatz function inspired by bounding Equation~\eqref{eq:pt-error} from above with the triangle inequality. Appendix~\ref{app:ansatz-bound} shows that this bound is a quadratic envelope plus a sum of squared sinusoids, all with nonnegative coefficients, but loose by a factor that grows with the number of coupled eigenstates. We retain its nonnegative functional form and fit its coefficients instead of computing them. This lets the fit find tighter amplitudes while ensuring that its predicted squared error is never negative. Truncated to $K$ terms, this gives the second Ansatz,
	\begin{equation}
		\epsilon \approx \sqrt{AT^2+\sum_{k=1}^{K}B_k\sin^2(\nu_kT)},
		\label{eq:revised}
	\end{equation}
	with $A\ge0$ and $B_k\ge0$. Since $B\sin^2(\nu T)=-\tfrac{B}{2}(\cos2\nu T-1)$, Equation~\eqref{eq:revised} is the real form of Equation~\eqref{eq:e19-fit} with every $\beta_k=0$ and every cosine amplitude $\alpha_k\le0$, at frequency $\omega=2\nu$. Every term is then nonnegative, so the prediction can never become negative. The fitting procedure is the same as for the real form, with the frequency limits rewritten for $\nu=\omega/2$ (Appendix~\ref{app:ansatz-fitting}).
	
	\begin{table*}[tbp]
		\centering
		\caption{Median $\log_{10}$ mean squared error of each fit at $K=10$ in each held-out range of evolution time, and the share of far-window points ($T=1000$ to $1010$) at which the fit overestimates the simulated error, underestimates it while staying positive, or predicts $\epsilon^2\le0$. Pooled over step sizes $\delta t=0.5$ and $1.0$ and over six to twelve qubits, 1{,}200 series per row. The range $T=21$ to $30$ is held out only for the $T\le20$ fits, and the log-MSE is computed over positive predictions. The last rows give the same quantities on the 2{,}400 series of orders one and two. The $p=1$ row is the commutator bound $\epsilon_{\mathrm{C}}=C_1T\delta t$ of Childs \textit{et al.}~\cite{childs2021}, with $C_1=\tfrac12\sum_{k<l}\lVert[H_k,H_l]\rVert$. The $p=2$ row uses a coefficient $C_2$ computed by the Quantum Hamiltonian Analysis Toolkit~\cite{krueger2026}, which omits some terms of the second-order expression, so it is an incomplete second-order commutator estimate rather than a rigorous bound. No fourth-order coefficient is available.}
		\label{tab:fit-summary}
		\begin{tabular}{llcrrrrrr}
			\toprule
			& & & \multicolumn{3}{c}{median log-MSE} & \multicolumn{3}{c}{far window} \\
			Form & Fit & $p$ & $T$ 21--30 & $T$ 101--110 & $T$ 1000--1010 & over & under & $\le0$ \\
			\midrule
			Eq.~\eqref{eq:e19-fit} & $T\le20$  & 1 & 0.0037 & 0.34 & 2.0 & 93\% & 5.5\% & 1.6\% \\
			&           & 2 & 0.0015 & 0.030 & 0.067 & 76\% & 21\% & 3.9\% \\
			&           & 4 & 0.00093 & 0.023 & 0.082 & 54\% & 37\% & 9.0\% \\
			& $T\le100$ & 1 & & $3.0\times10^{-5}$ & 0.12 & 80\% & 18\% & 2.2\% \\
			&           & 2 & & $2.2\times10^{-6}$ & $3.9\times10^{-5}$ & 56\% & 44\% & 0.3\% \\
			&           & 4 & & $4.5\times10^{-6}$ & $1.4\times10^{-4}$ & 44\% & 53\% & 2.1\% \\
			\midrule
			Eq.~\eqref{eq:revised} & $T\le20$  & 1 & 0.00017 & 0.15 & 1.4 & 83\% & 17\% & 0\% \\
			&           & 2 & $1.2\times10^{-4}$ & 0.012 & 0.030 & 65\% & 35\% & 0\% \\
			&           & 4 & 0.00045 & 0.017 & 0.12 & 35\% & 65\% & 0\% \\
			& $T\le100$ & 1 & & 0.00027 & 0.090 & 72\% & 28\% & 0\% \\
			&           & 2 & & $8.3\times10^{-5}$ & $1.1\times10^{-4}$ & 51\% & 49\% & 0\% \\
			&           & 4 & & 0.00067 & 0.0013 & 34\% & 66\% & 0\% \\
			\midrule
			commutator bound & none & 1 & 6.1 & 9.2 & 15 & 100\% & 0\% & 0\% \\
			Incomplete 2nd-order est. & none & 2 & 7.2 & 9.5 & 11 & 100\% & 0\% & 0\% \\
			\bottomrule
		\end{tabular}
	\end{table*}
	
	Fitted on $T\le100$, Equation~\eqref{eq:revised} reaches a median far-window $\log_{10}$ mean squared error of 0.0027, typical errors of about 13 percent. Lengthening the training window improves far-window accuracy by a factor of 50. The real form of Equation~\eqref{eq:e19-fit} is the more accurate of the two on the long window at every qubit count, by factors of 1.7 to 16 depending on qubit count and step size. On the short window Equation~\eqref{eq:revised} is as accurate or more so at every qubit count, and clearly ahead at ten.
	
	Equation~\eqref{eq:revised} overshoots the far window for the same reason as the real form, since slow lines below the floor are absorbed into $A$. From a practical perspective, a model that is biased to overpredict the Trotter state error can be useful for similar reasons as an upper bound. In practice, it is preferable to overpredict the error and use a needlessly accurate Trotterization than to underpredict it and obtain an incorrect result. At first order the share of far-window points it lies above grows with system size. At six qubits both windows fit the series almost exactly, and the fit overestimates the simulated error at only 51 to 62 percent of far-window points. At twelve qubits it does so at 96 to 97 percent of points when fitted on $T\le20$ and 87 percent when fitted on $T\le100$, at both step sizes. It underestimates more often than the real form at first order, but it never predicts a negative squared error (Table~\ref{tab:fit-summary}). At orders two and four between 30 and 72 percent of far-window points fall below the predicted curve.
	
	\subsection{Summary of the two Ans\"atze}
	\label{sec:fit-summary}
	
	Table~\ref{tab:fit-summary} collects the accuracy of both forms in every held-out time range, together with the direction of their far-window errors, by training window and Trotter order. Equation~\eqref{eq:revised} never predicts a negative squared error, and at first order it overestimates most far-window points. The real form overestimates even more often at first order, but some of its far-window predictions fall to zero or below. The commutator bound overestimates the far-window error by three to four orders of magnitude, against about a factor of two or less for either fit on the long window.

	\section{Discussion}
	\label{sec:discussion}
	
	In this paper we explore the ramifications of a first-order approximation of Trotter state error provided by perturbation theory. We observe predicted oscillations in the error of a given initial state evolved for time $T$, and verify that these predictions are consistent with exact simulations of 150 ten-qubit molecular Hamiltonians, Trotterized and evolved from the Hartree--Fock state, agreeing to within ten percent for 91.7 percent of samples at $\delta t=0.5$.
	
	This insight offers a new way of viewing Trotter state errors that can inform future efforts to make specific predictions. Characterizing the evolution of errors in time as a combination of oscillations gives us an estimate of the number of $T$ values needed from one series to make a prediction that will generalize to large $T$. Our curve-fitting models in Section~\ref{sec:fitting} demonstrate this concept with typical errors of 11 to 19 percent at ten qubits, pooling all three orders, for $1000\le T\le1010$ when trained on $T\le100$, although their accuracy decreases as the system size grows.
	
	The perturbative estimate and fitted Ans\"atze are both far closer to the observed state error than the operator bounds of Childs \textit{et al.}~\cite{childs2021}. This is partially by construction, as our approaches look at the error of a specific initial state rather than the worst general case. However, we still argue that this approach could be more beneficial in practice when implementing a quantum algorithm with a specific initial state in mind.
	
	While the two modeling approaches we demonstrate are computationally prohibitive for large system sizes, the intuition they develop could lead to a machine learning model that will be useful in a regime where quantum advantage is achieved. The exact estimate of Equation~\eqref{eq:pt-error} requires fully solving the Hamiltonian in question, which eliminates the need for Trotterization in the first place. The curve-fitting approaches are useful to extrapolate to large $T$, but they require exactly simulated data for the system in question. Future work could leverage the knowledge that Trotter state errors approximately follow the oscillating functional form of Equation~\eqref{eq:spectrum} to train a machine learning model to predict errors at large $T$.
	
	\begin{acknowledgments}
		The research presented in this article was supported by the NNSA's Advanced
		Simulation and Computing Beyond Moore's Law program at Los Alamos National
		Laboratory and the Laboratory Directed Research and Development program of Los
		Alamos National Laboratory under project number 20260043DR. This work has been
		assigned LANL technical report number LA-UR-26-30387.
	\end{acknowledgments}
	
	\appendix
	\section{Oscillation patterns across the dataset}
	\label{app:grids}
	
	The figures below give the complete view of the behavior described in Section~\ref{sec:observation}, one figure per molecule and one row of panels per Trotter order, across every bond length and active space in the dataset. Oscillatory behavior is widespread across Trotter orders, active spaces, and geometries.
	
	\begin{figure*}[tbp]
		\centering
		\includegraphics[width=1.0\linewidth]{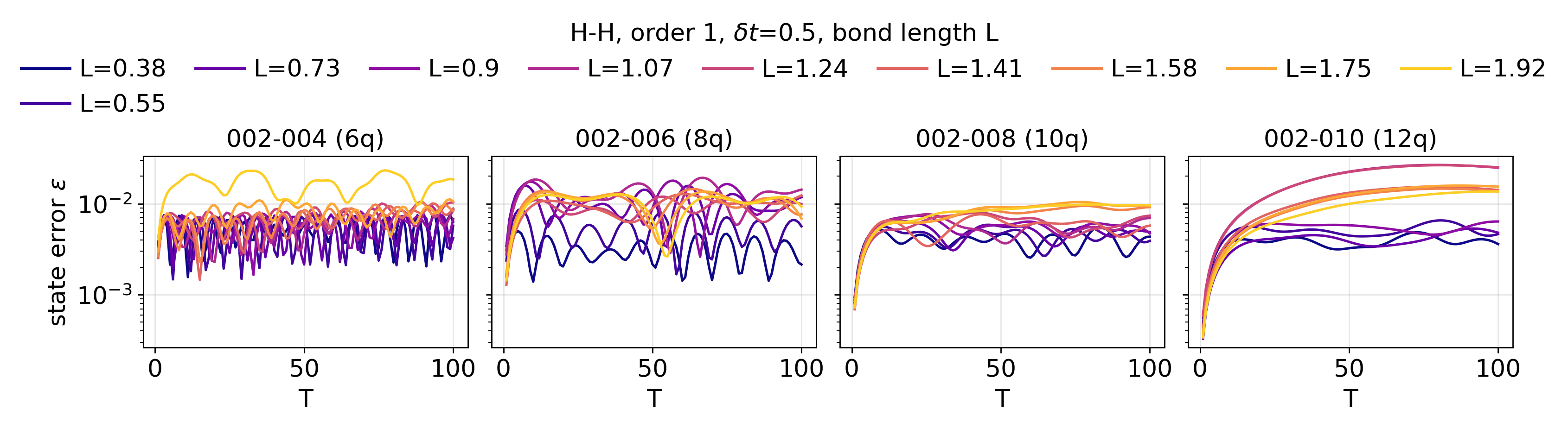}\\[0.5em]
		\includegraphics[width=1.0\linewidth]{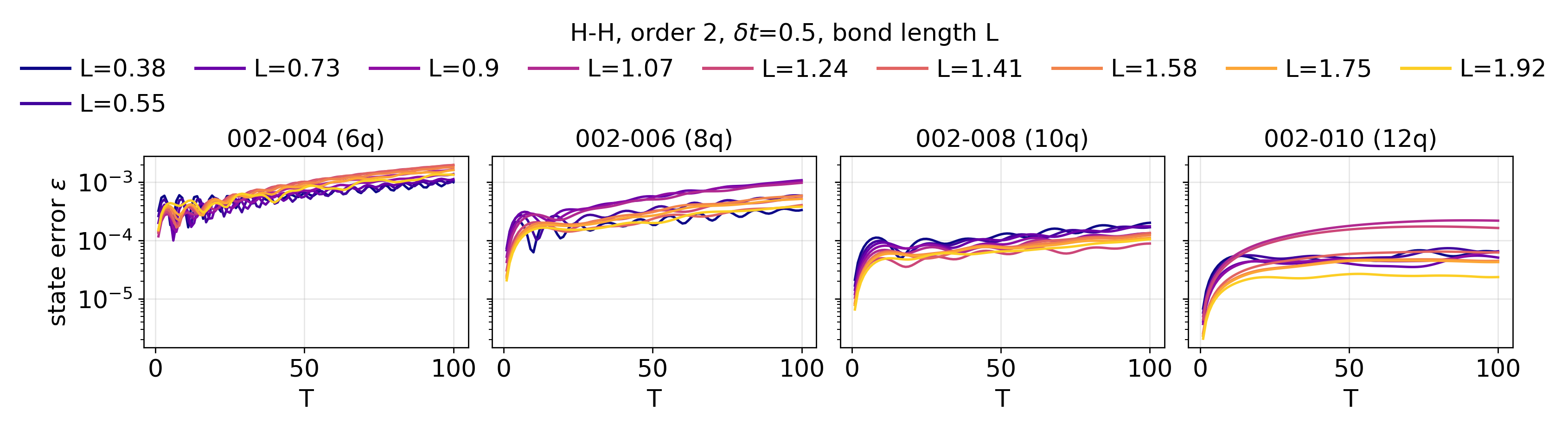}\\[0.5em]
		\includegraphics[width=1.0\linewidth]{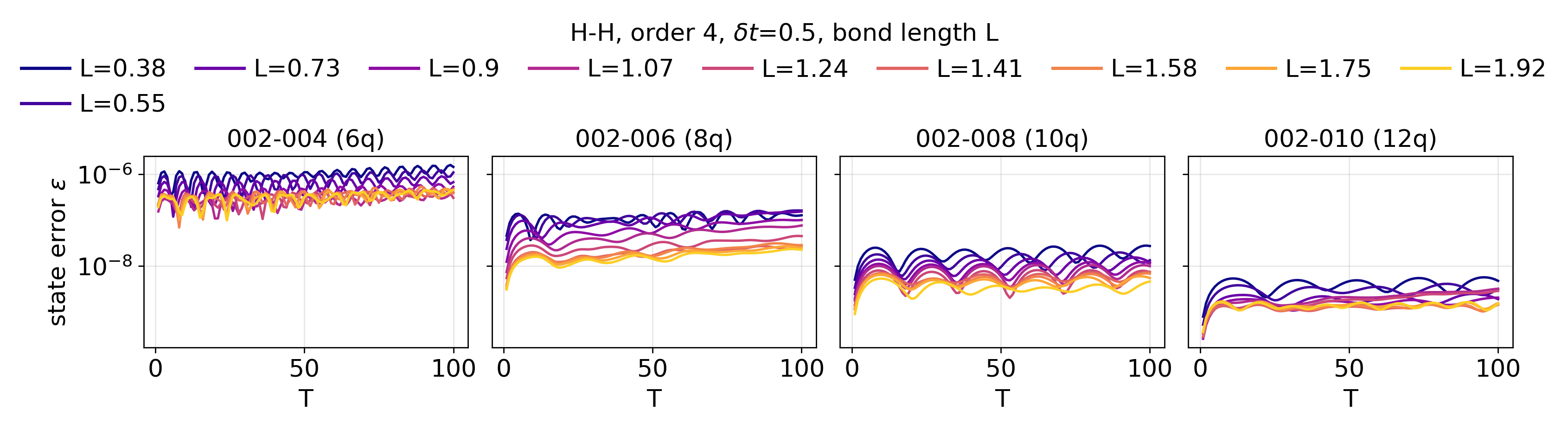}
		\caption{H-H state error against evolution time for $T=1$ to $100$ at $\delta t=0.5$, at Trotter orders 1, 2 and 4 from top to bottom, resolved by bond length and active space.}
		\label{fig:app-H-H}
	\end{figure*}
	
	\begin{figure*}[tbp]
		\centering
		\includegraphics[width=1.0\linewidth]{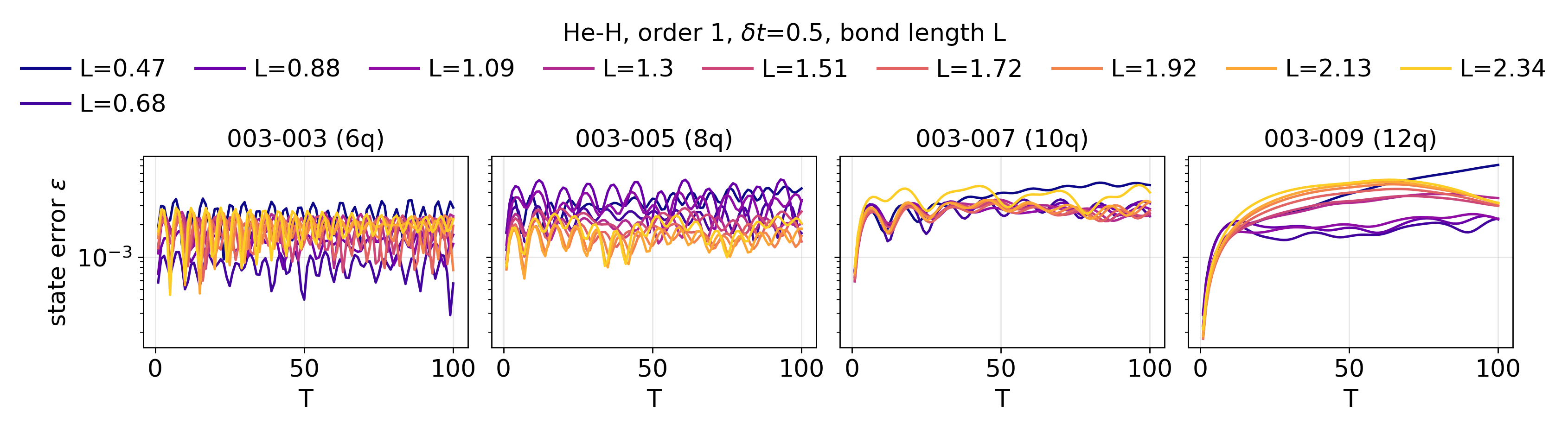}\\[0.5em]
		\includegraphics[width=1.0\linewidth]{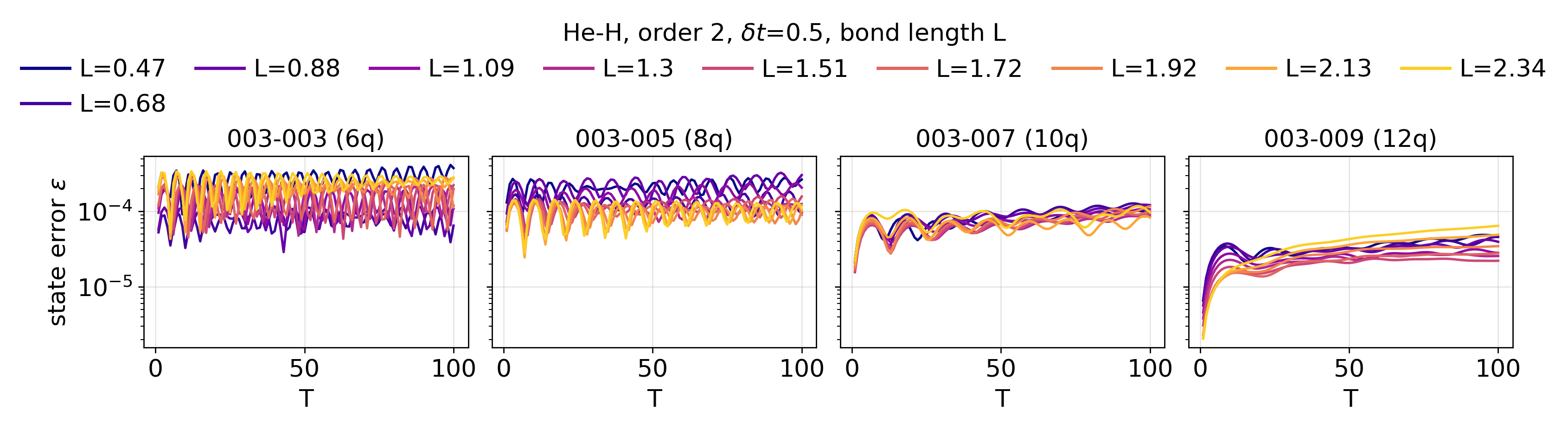}\\[0.5em]
		\includegraphics[width=1.0\linewidth]{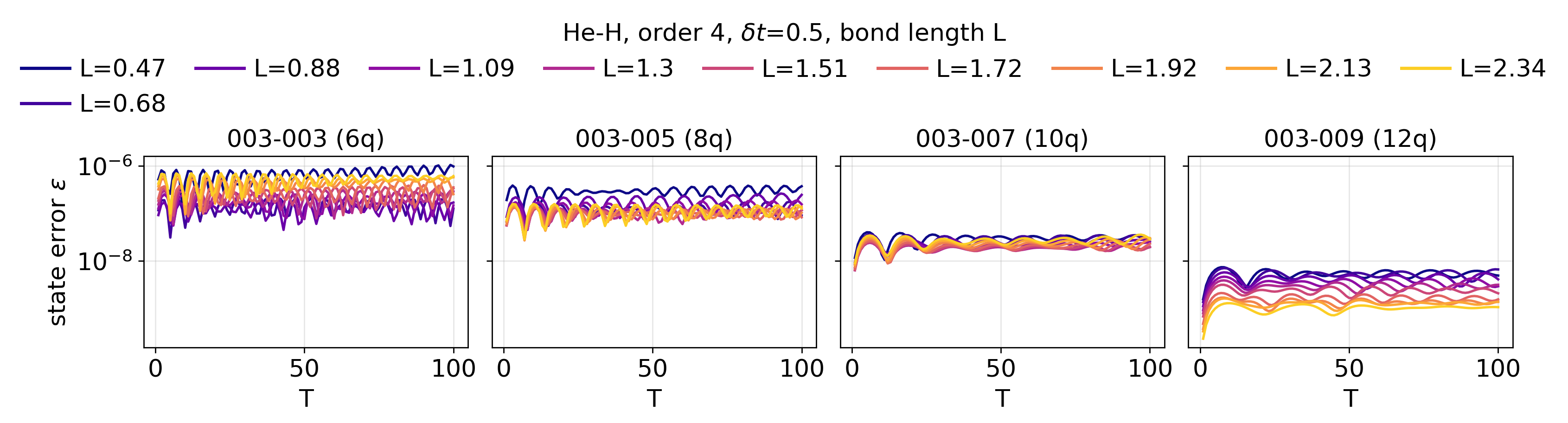}
		\caption{He-H state error against evolution time for $T=1$ to $100$ at $\delta t=0.5$, at Trotter orders 1, 2 and 4 from top to bottom, resolved by bond length and active space.}
		\label{fig:app-He-H}
	\end{figure*}
	
	\begin{figure*}[tbp]
		\centering
		\includegraphics[width=1.0\linewidth]{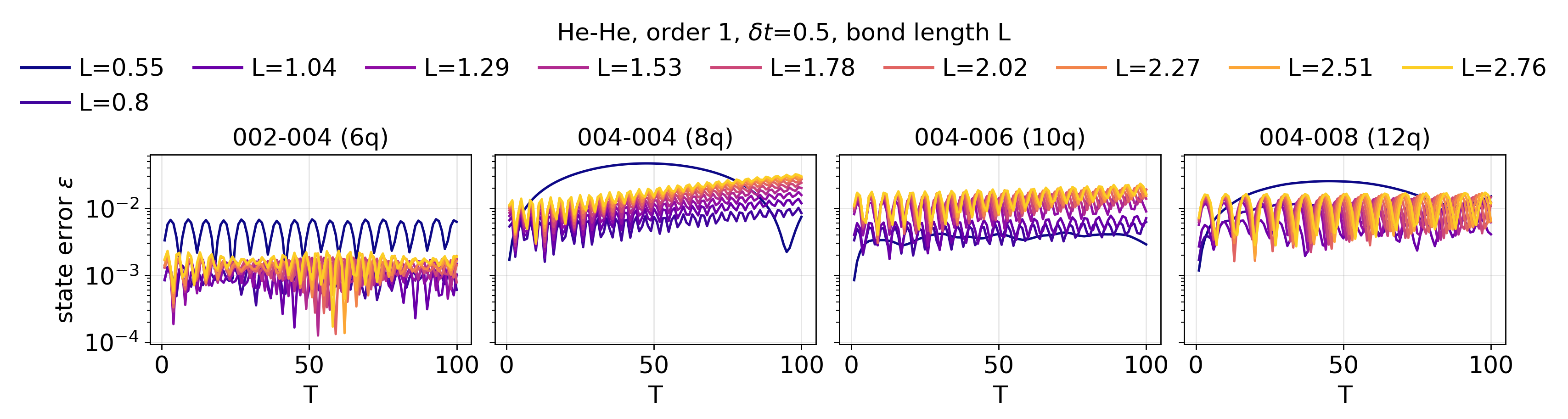}\\[0.5em]
		\includegraphics[width=1.0\linewidth]{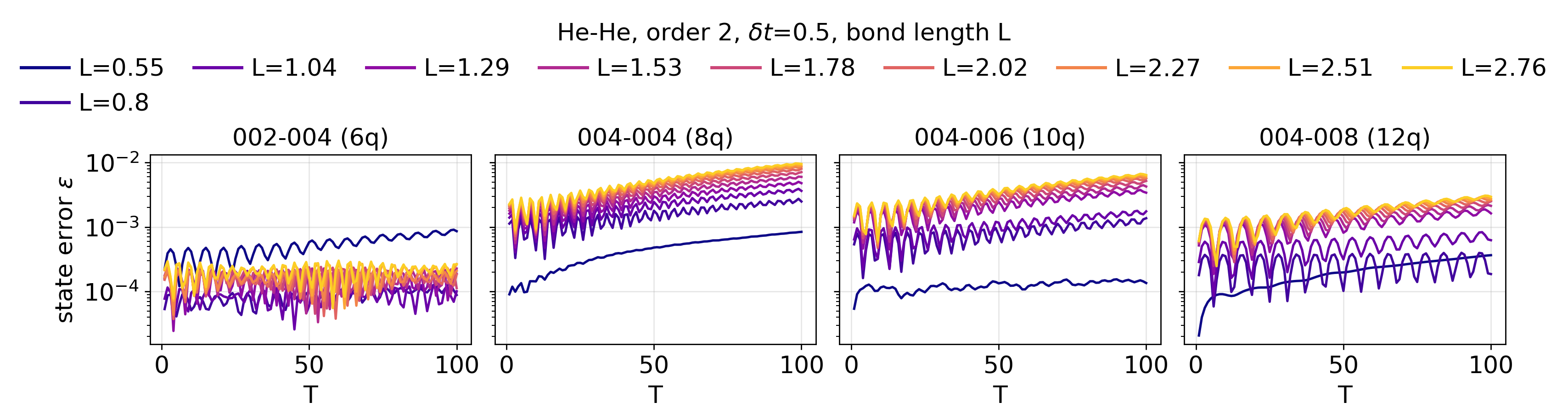}\\[0.5em]
		\includegraphics[width=1.0\linewidth]{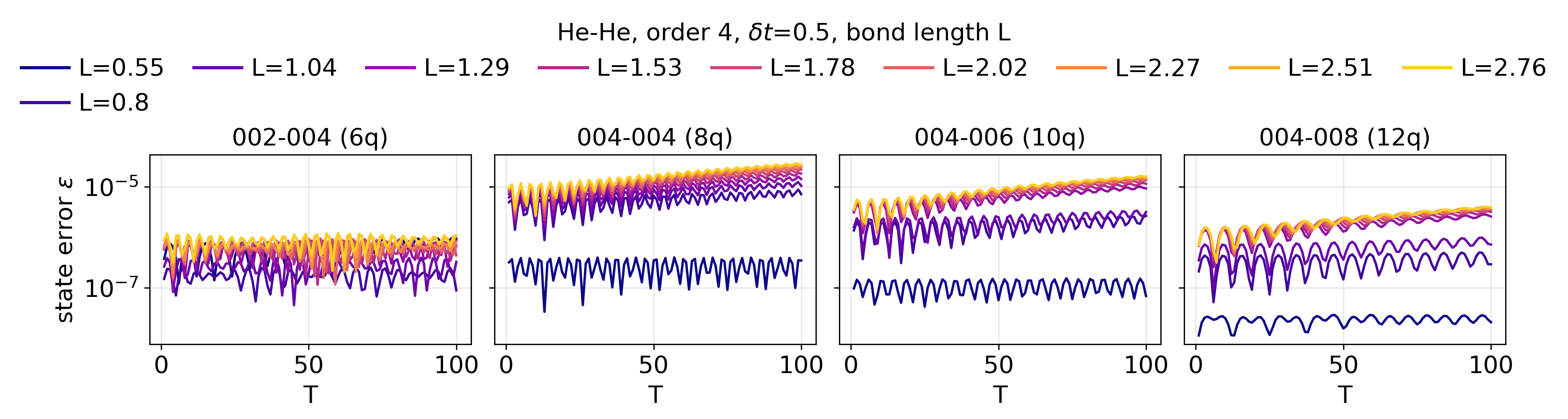}
		\caption{He-He state error against evolution time for $T=1$ to $100$ at $\delta t=0.5$, at Trotter orders 1, 2 and 4 from top to bottom, resolved by bond length and active space. This is the molecule for which the perturbative estimate of Section~\ref{sec:accuracy} is least accurate.}
		\label{fig:app-He-He}
	\end{figure*}
	
	\begin{figure*}[tbp]
		\centering
		\includegraphics[width=1.0\linewidth]{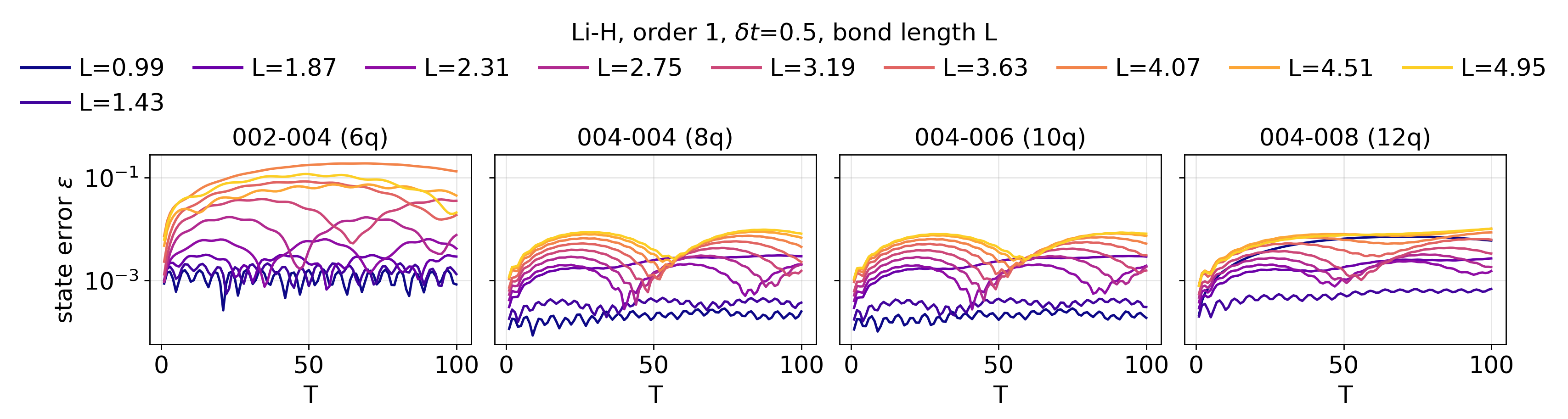}\\[0.5em]
		\includegraphics[width=1.0\linewidth]{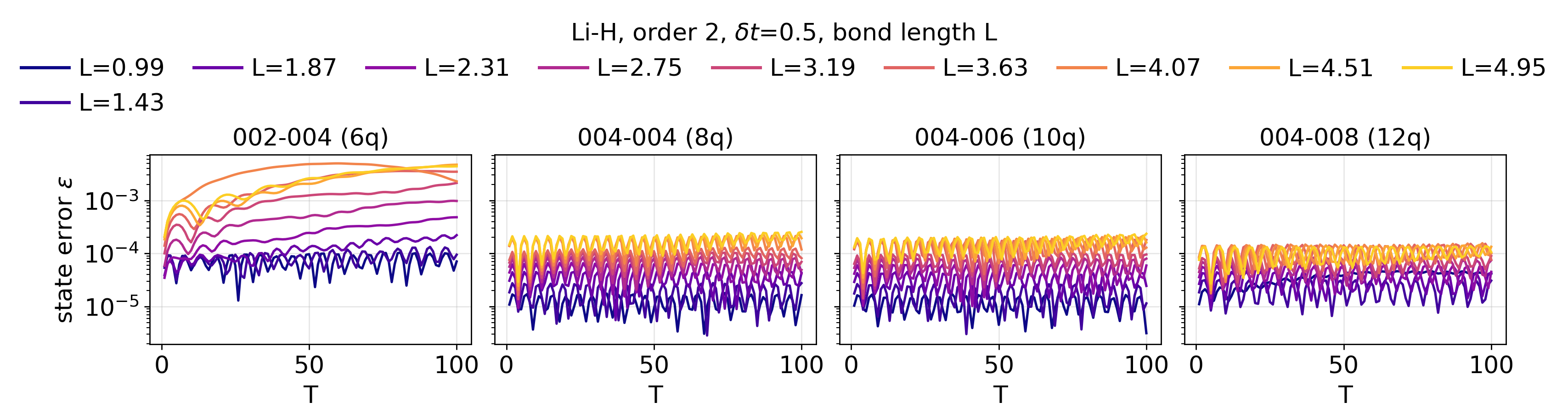}\\[0.5em]
		\includegraphics[width=1.0\linewidth]{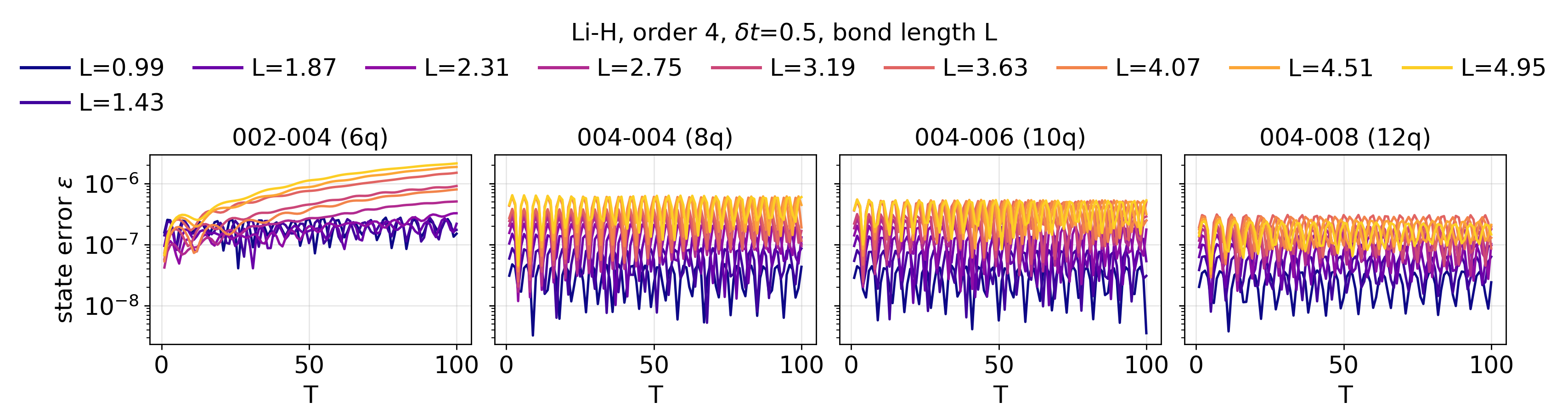}
		\caption{Li-H state error against evolution time for $T=1$ to $100$ at $\delta t=0.5$, at Trotter orders 1, 2 and 4 from top to bottom, resolved by bond length and active space.}
		\label{fig:app-Li-H}
	\end{figure*}
	
	\begin{figure*}[tbp]
		\centering
		\includegraphics[width=1.0\linewidth]{t_vs_error_by_active_grid_dt0.5/1/Li-Li.png}\\[0.5em]
		\includegraphics[width=1.0\linewidth]{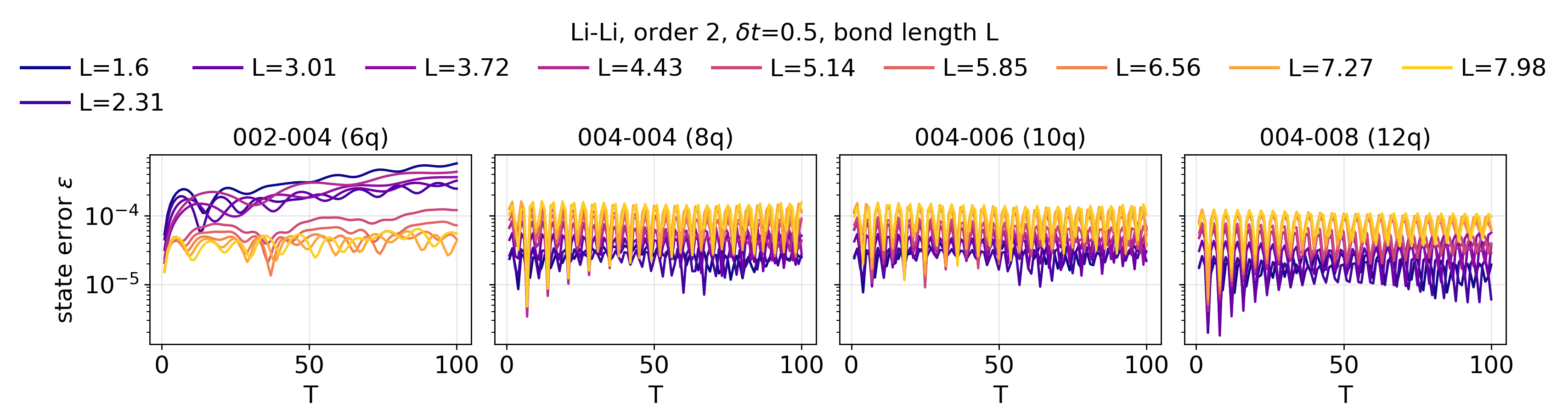}\\[0.5em]
		\includegraphics[width=1.0\linewidth]{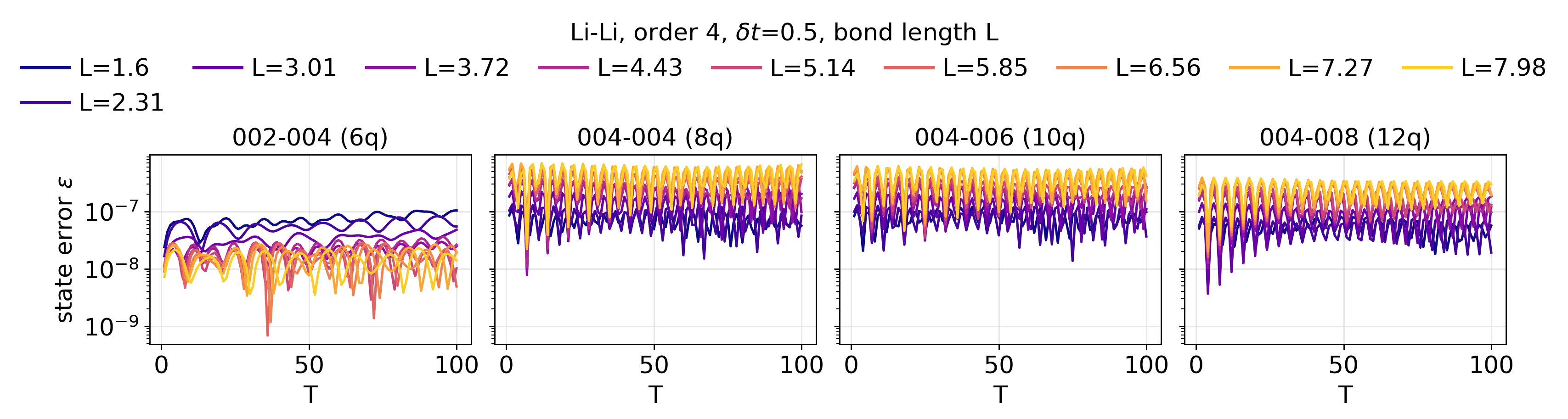}
		\caption{Li-Li state error against evolution time for $T=1$ to $100$ at $\delta t=0.5$, at Trotter orders 1, 2 and 4 from top to bottom, resolved by bond length and active space. The short oscillation periods visible here approach the resolution limit of the integer time grid discussed in Section~\ref{sec:spectrum}.}
		\label{fig:app-Li-Li}
	\end{figure*}
	
	\begin{figure*}[tbp]
		\centering
		\includegraphics[width=1.0\linewidth]{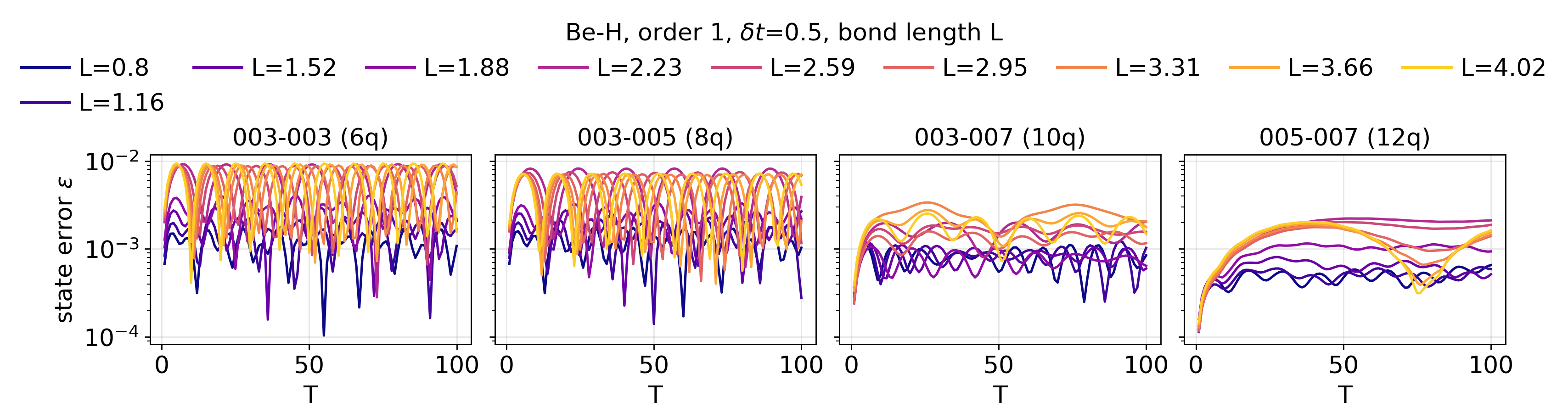}\\[0.5em]
		\includegraphics[width=1.0\linewidth]{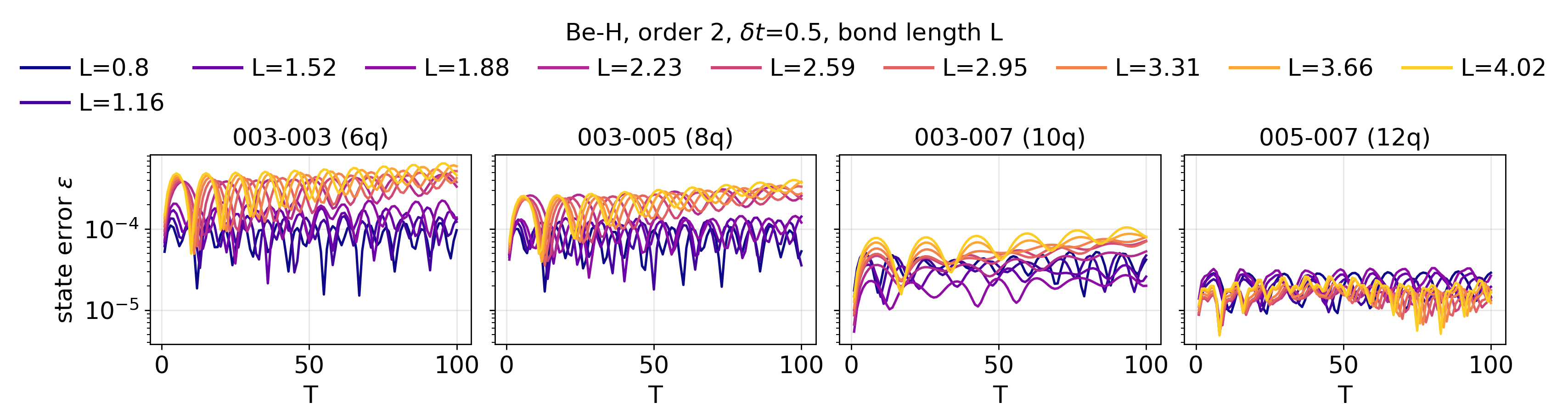}\\[0.5em]
		\includegraphics[width=1.0\linewidth]{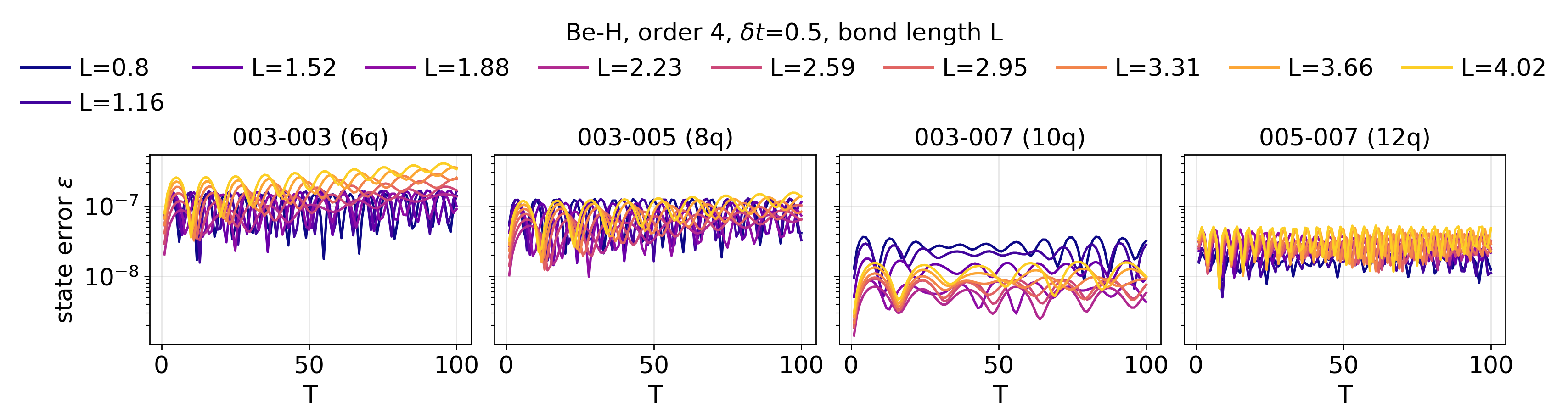}
		\caption{Be-H state error against evolution time for $T=1$ to $100$ at $\delta t=0.5$, at Trotter orders 1, 2 and 4 from top to bottom, resolved by bond length and active space.}
		\label{fig:app-Be-H}
	\end{figure*}
	
	\begin{figure*}[tbp]
		\centering
		\includegraphics[width=1.0\linewidth]{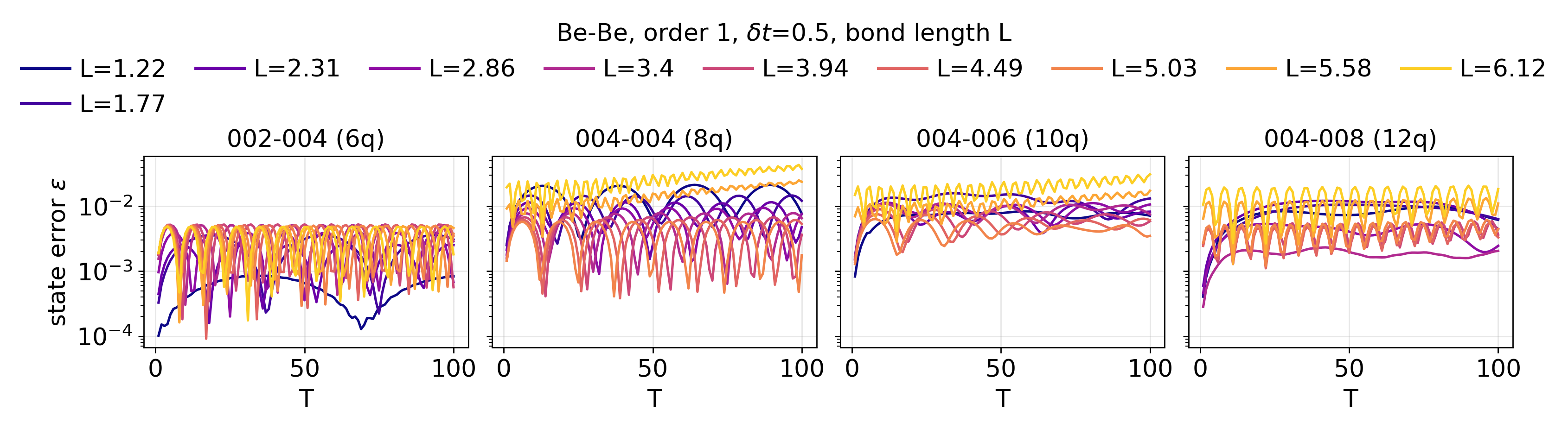}\\[0.5em]
		\includegraphics[width=1.0\linewidth]{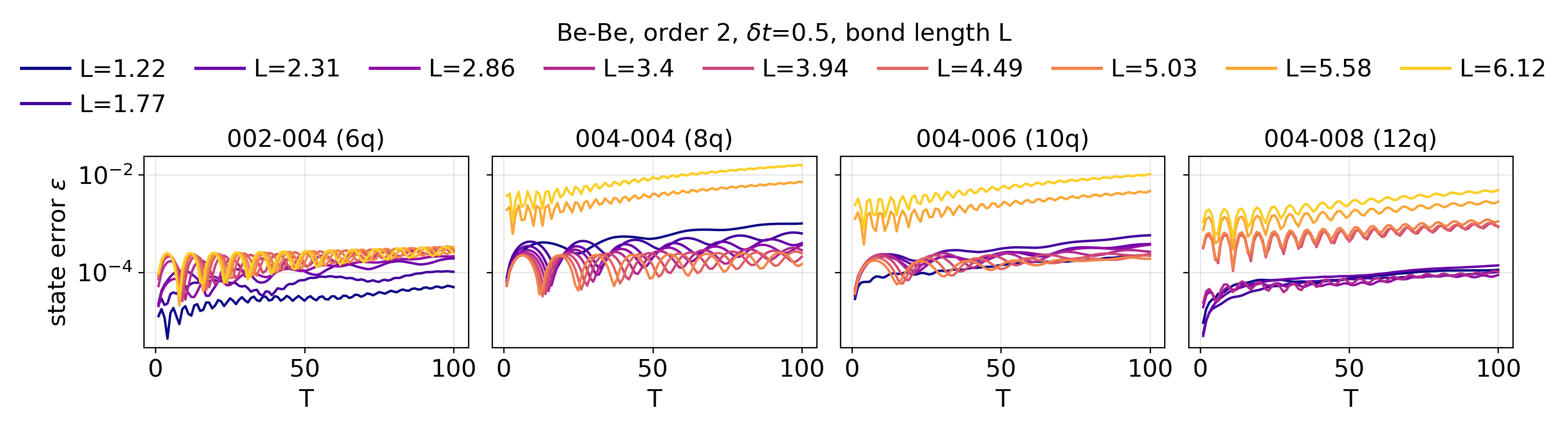}\\[0.5em]
		\includegraphics[width=1.0\linewidth]{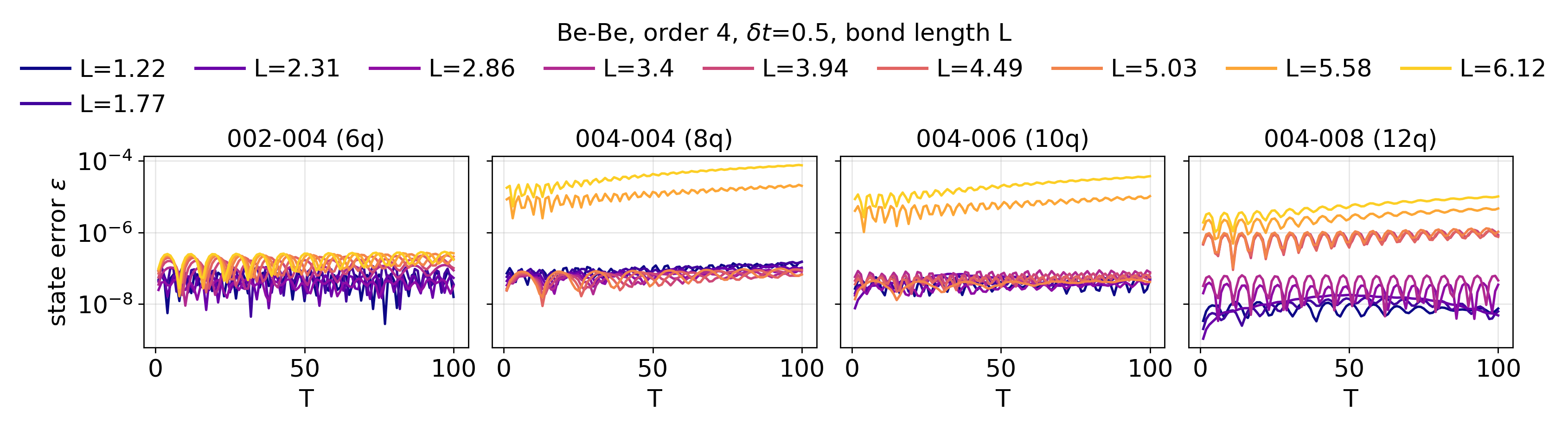}
		\caption{Be-Be state error against evolution time for $T=1$ to $100$ at $\delta t=0.5$, at Trotter orders 1, 2 and 4 from top to bottom, resolved by bond length and active space.}
		\label{fig:app-Be-Be}
	\end{figure*}
	
	\begin{figure*}[tbp]
		\centering
		\includegraphics[width=1.0\linewidth]{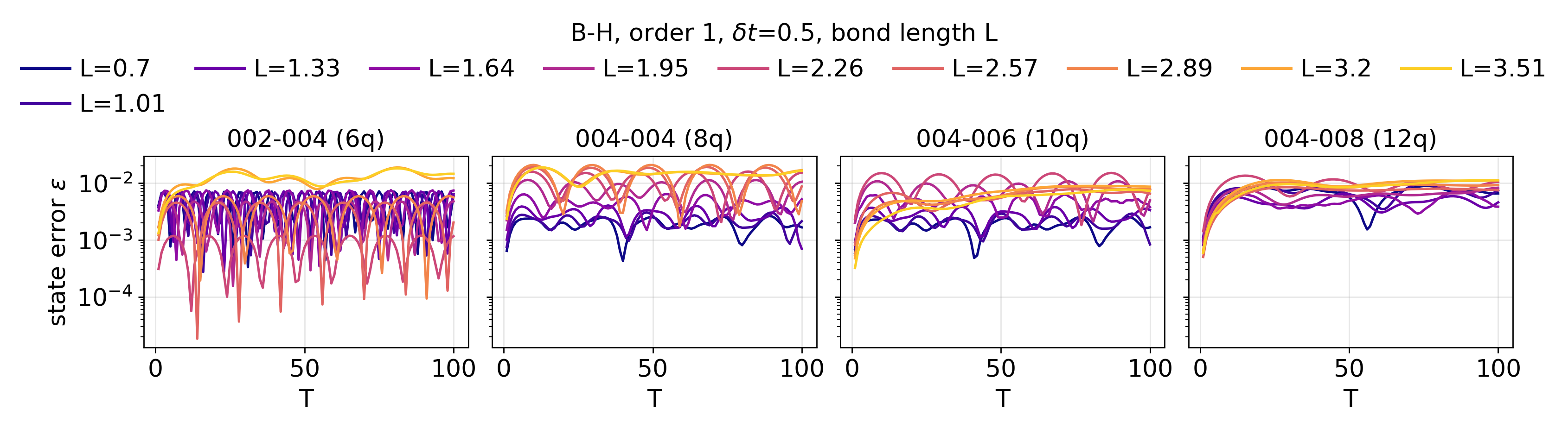}\\[0.5em]
		\includegraphics[width=1.0\linewidth]{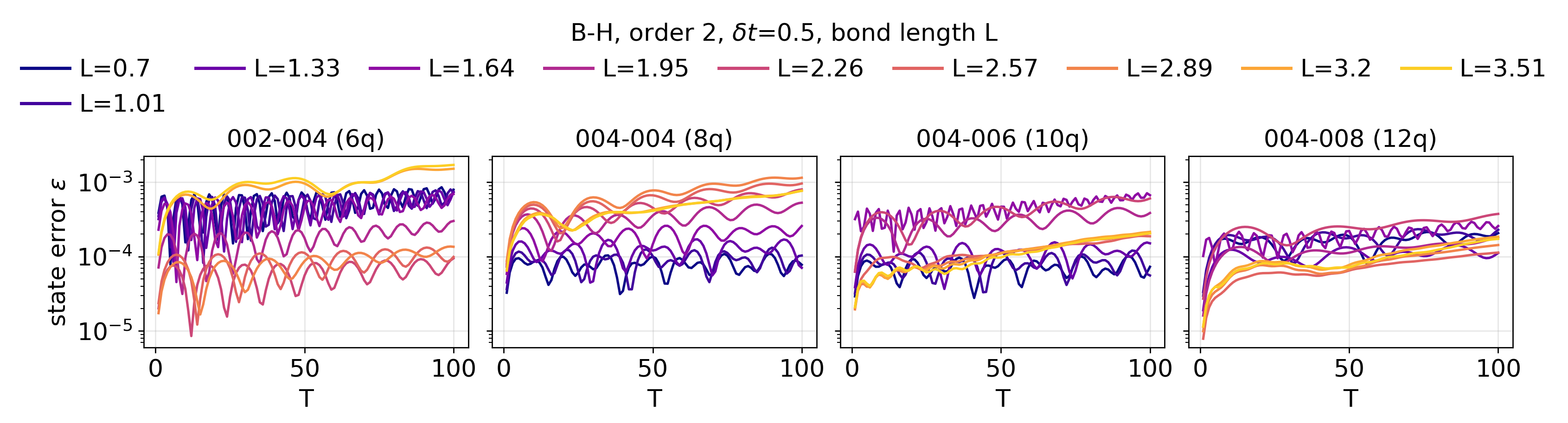}\\[0.5em]
		\includegraphics[width=1.0\linewidth]{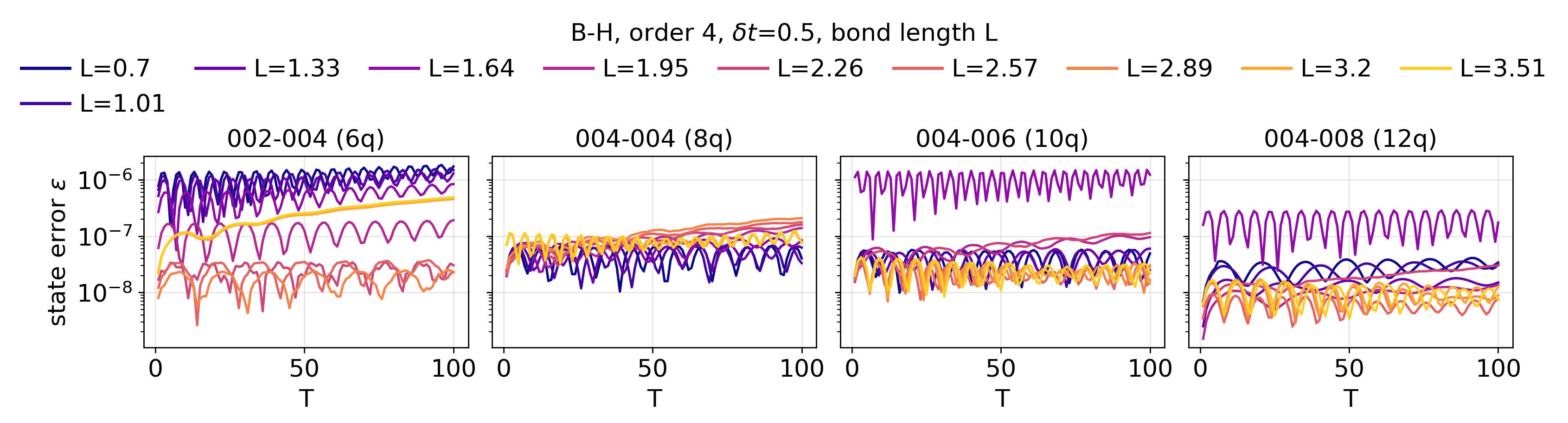}
		\caption{B-H state error against evolution time for $T=1$ to $100$ at $\delta t=0.5$, at Trotter orders 1, 2 and 4 from top to bottom, resolved by bond length and active space.}
		\label{fig:app-B-H}
	\end{figure*}
	
	\begin{figure*}[tbp]
		\centering
		\includegraphics[width=1.0\linewidth]{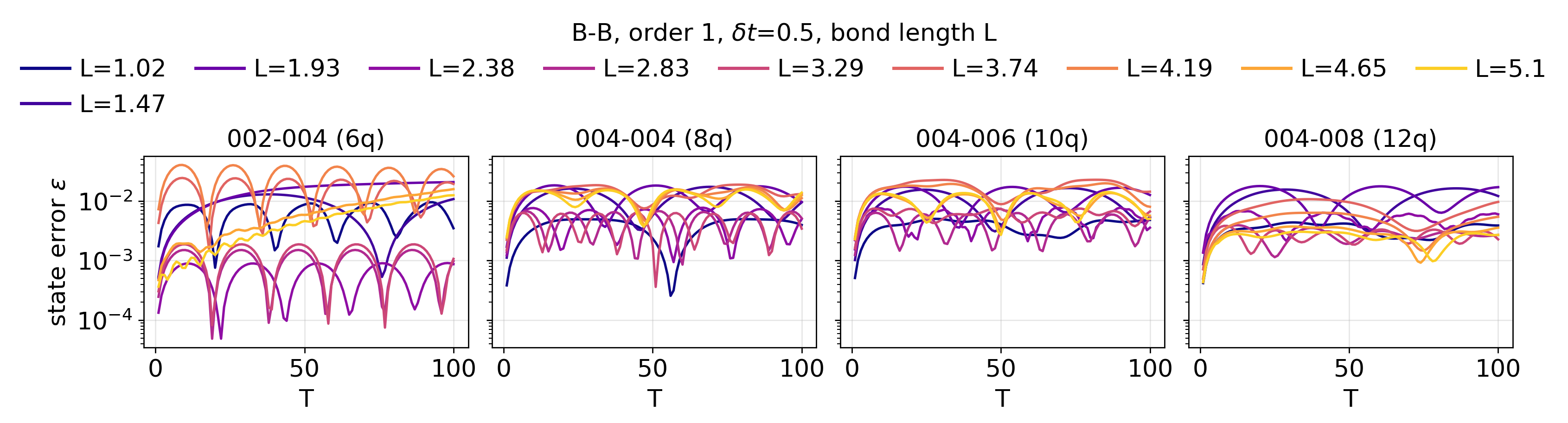}\\[0.5em]
		\includegraphics[width=1.0\linewidth]{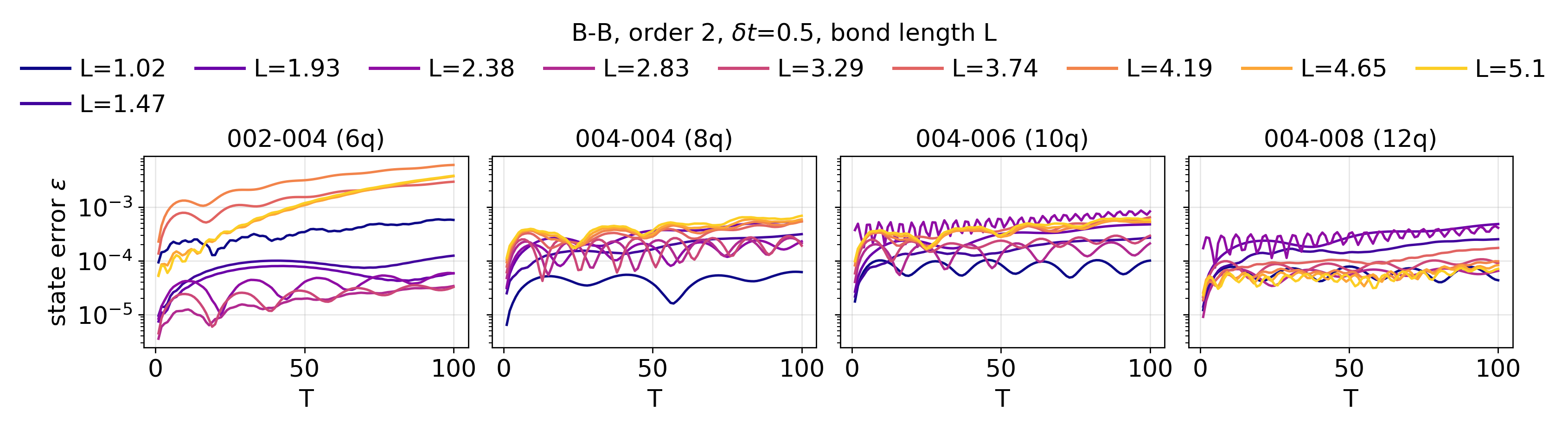}\\[0.5em]
		\includegraphics[width=1.0\linewidth]{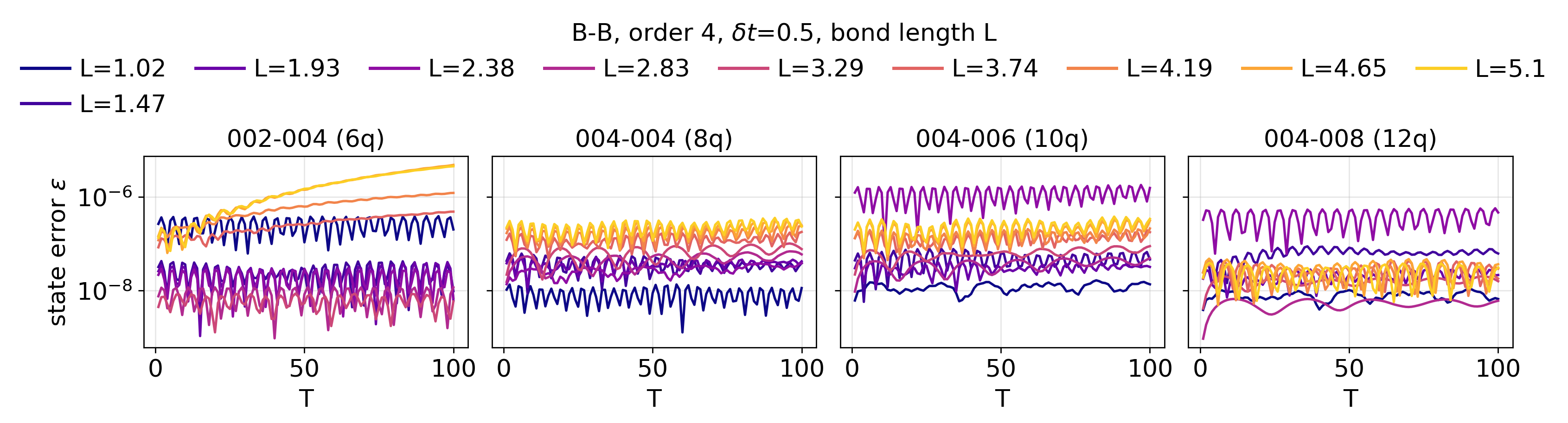}
		\caption{B-B state error against evolution time for $T=1$ to $100$ at $\delta t=0.5$, at Trotter orders 1, 2 and 4 from top to bottom, resolved by bond length and active space.}
		\label{fig:app-B-B}
	\end{figure*}
	
	\clearpage
	\onecolumngrid
	\begin{center}
		\includegraphics[width=\textwidth]{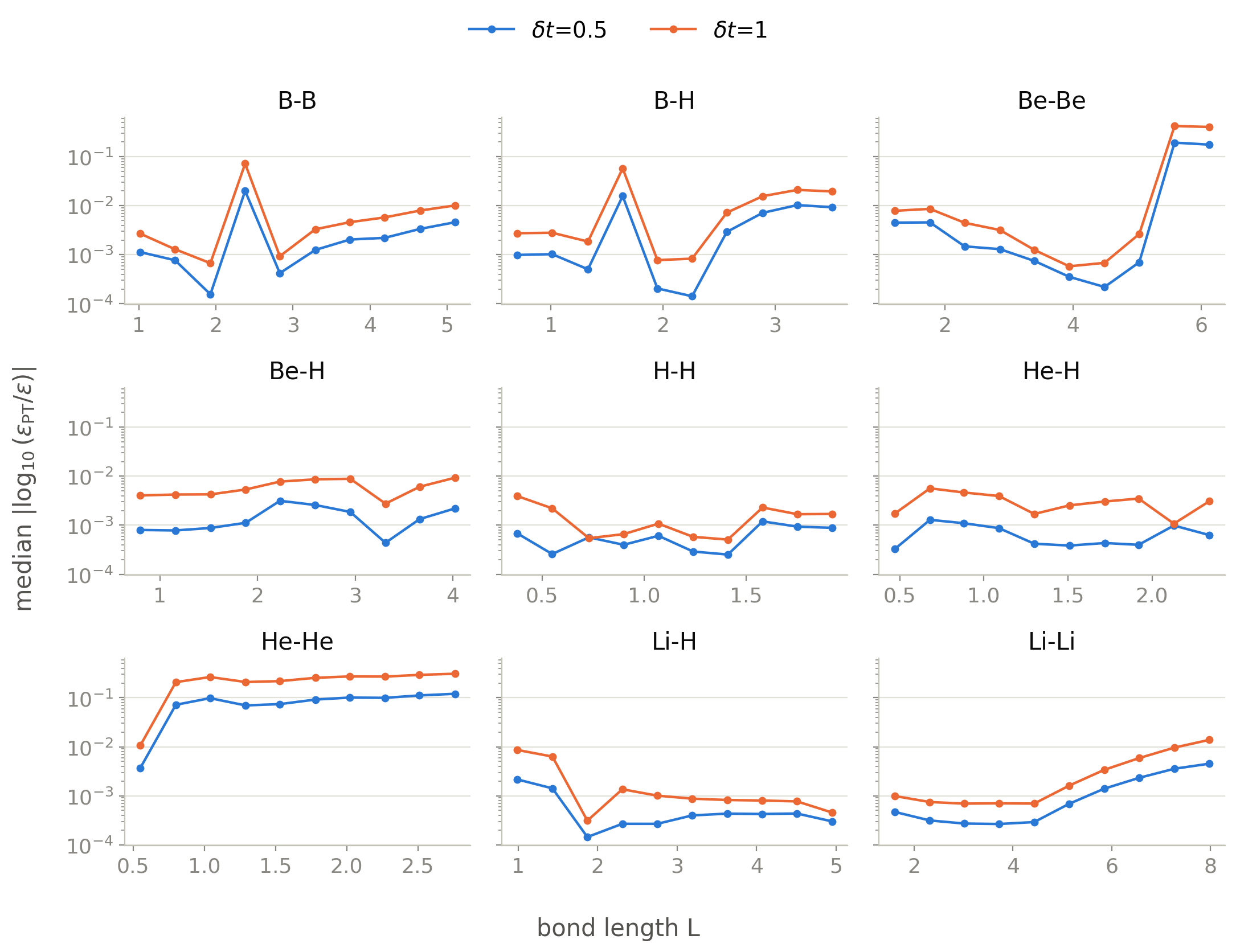}
		\captionof{figure}{Median absolute logarithmic ratio $\rho$ between the perturbative estimate and simulation as a function of bond length $L$, in the hgbs-5 basis. Each panel represents one molecule, with one curve per step size. The error rises at large bond lengths for Be-Be, and B-B and B-H show isolated peaks at single bond lengths. He-He is inaccurate at nearly every bond length except the shortest. Apart from these cases, no clear and consistent dependence of approximation accuracy on bond length appears across the dataset.}
		\label{fig:by-molecule}
	\end{center}
	\vspace{1em}
	\twocolumngrid
	
	\section{Accuracy by molecule and bond length}
	\label{app:by-molecule}
	
	Figure~\ref{fig:by-molecule} resolves the accuracy of the perturbative estimate by molecule and bond length.
	
	\section{Derivation and fitting of the two Ans\"atze}
	\label{app:ansatz}
	
	\subsection{The exact spectrum}
	\label{app:spectrum}
	
	We derive Equation~\eqref{eq:spectrum} from Equation~\eqref{eq:pt-error} for a general order $p$, writing $V$ for $V_p$ and $\epsilon$ for the perturbative estimate $\epsilon_{\mathrm{PT}}$. Let $D_n$ be the set of eigenstates degenerate with $n$, including $n$ itself, so that $\Delta_{nm}=0$ for $m\in D_n$. Define
	\begin{equation}
		\begin{gathered}
			W_{nm}=V_{nm}a_m,\qquad d_n=\sum_{m\in D_n}W_{nm},\\
			u_{nm}=\frac{W_{nm}}{\Delta_{nm}}\ \ (m\notin D_n),\qquad g_n=\sum_{m\notin D_n}u_{nm}.
		\end{gathered}
		\label{eq:app-defs}
	\end{equation}
	Equation~\eqref{eq:pt-error} then reads $\epsilon^2/\delta t^{\,2p}=\sum_n|c_n(T)|^2$, where separating the constant and oscillating parts of $e^{i\Delta_{nm}T}-1$ gives
	\begin{equation}
		\begin{gathered}
			c_n(T)=T\,d_n+i\,g_n-i\,S_n(T),\\
			S_n(T)=\sum_{m\notin D_n}u_{nm}\,e^{i\Delta_{nm}T}.
		\end{gathered}
		\label{eq:app-cn}
	\end{equation}
	The three pieces are linear in $T$, constant, and oscillating. Expanding the squared modulus gives
	\begin{equation}
		\begin{split}
			|c_n|^2={}&T^2|d_n|^2+2T\,\mathrm{Im}\bigl(d_n\overline{g_n}\bigr)+|g_n|^2\\
			&+\sum_{m\notin D_n}2\,\mathrm{Re}\bigl(-\overline{g_n}\,u_{nm}\,e^{i\Delta_{nm}T}\bigr)\\
			&+T\sum_{m\notin D_n}2\,\mathrm{Re}\bigl(-i\,\overline{d_n}\,u_{nm}\,e^{i\Delta_{nm}T}\bigr)\\
			&+|S_n(T)|^2 .
		\end{split}
		\label{eq:app-expand}
	\end{equation}
	The last term still contains products of oscillations. Since $\Delta_{nm}-\Delta_{nm'}=E_{m'}-E_m$, it expands to
	\begin{equation}
		|S_n(T)|^2=\sum_{m,m'\notin D_n}u_{nm}\overline{u_{nm'}}\,e^{i(E_{m'}-E_m)T}.
		\label{eq:app-bohr}
	\end{equation}
	Pairs with $E_m=E_{m'}$ have zero frequency and contribute a constant. Each remaining pair combines with its mirror image $(m',m)$, which has the opposite frequency and the conjugate weight, into a single real oscillation.
	
	Summing over $n$ and collecting the nonoscillatory terms gives the coefficients
	\begin{equation}
		\begin{aligned}
			A &= \sum_n |d_n|^2,\\
			b &= 2\sum_n \operatorname{Im}\!\bigl(d_n\overline{g_n}\bigr),\\
			\kappa &= \sum_n\Biggl(
			|g_n|^2
			+\sum_{\mathcal{E}\ne E_n}
			\Biggl|\sum_{m:E_m=\mathcal{E}}u_{nm}\Biggr|^2
			\Biggr),
		\end{aligned}
		\label{eq:spectrum-coefficients}
	\end{equation}
	where $\mathcal{E}$ runs over distinct eigenvalues. The oscillating part splits into two families. Bohr lines come from Equation~\eqref{eq:app-bohr} and sit at $\omega=E_{m'}-E_m>0$ with weight $z=\sum_n u_{nm}\overline{u_{nm'}}$, where the sum runs over rows $n$ degenerate with neither $m$ nor $m'$. Coupling lines sit at $\omega=\Delta_{nm}$ with weight $z=-\overline{g_n}\,u_{nm}$, each carrying a partner of weight $z'=-i\,\overline{d_n}\,u_{nm}$ that grows linearly in $T$. A coupling line at negative frequency is moved to $|\omega|$ by conjugating its weight, which leaves the real part unchanged. Adding the weights of all bounded lines that share a frequency gives $z_k$, and doing the same for the linearly growing lines gives $z'_k$. The result is Equation~\eqref{eq:spectrum}.
	
	\subsection{The real form}
	\label{app:ansatz-real}
	
	Suppose that every term $H_j$ is a real symmetric matrix and that the initial state is real. The eigenvectors of $H$ can then be chosen real, so every overlap $a_m$ is real. The correction $V_p$ is a linear combination of nested commutators of $p+1$ terms. Each term enters the exponent of the product formula as $-i\delta t H_j$, so these commutators carry a factor $(-i)^{p+1}$. One factor of $-i$ belongs to the prefactor of $H_{\mathrm{eff}}$, which leaves
	\begin{equation}
		V_p=(-i)^p R_p,
		\label{eq:app-parity}
	\end{equation}
	where $R_p$ is a real matrix. Since $V_p$ is Hermitian, it is purely imaginary and antisymmetric at first order, and real and symmetric at orders two and four.
	
	In either case $d_n$, $u_{nm}$ and $g_n$ are all purely imaginary or all real, so the product of any one of them with the conjugate of another is real. This has three consequences for Equation~\eqref{eq:spectrum}. The linear coefficient $b$ is zero, because $d_n\overline{g_n}$ has no imaginary part. Every bounded weight $z_k$ is real, so the bounded lines are pure cosines. Every weight $z'_k$ is purely imaginary, so the $T$-weighted lines are pure sines. The frequencies of the $T$-weighted lines are all coupling-line frequencies, so both sums can share one list of frequencies $\omega_k$, with $z'_k=0$ where a line has no $T$-weighted partner. Defining
	\begin{equation}
		\alpha_k=2\,\delta t^{\,2p}z_k,\qquad \beta_k=-2\,\delta t^{\,2p}\,\mathrm{Im}\,z'_k,
		\label{eq:app-alphabeta}
	\end{equation}
	and absorbing the factor $\delta t^{\,2p}$ into $A$ and $\kappa$, the spectrum becomes
	\begin{equation}
		\epsilon^2=AT^2+\kappa+\sum_k\alpha_k\cos\omega_kT+T\sum_k\beta_k\sin\omega_kT.
		\label{eq:app-real}
	\end{equation}
	The two evolutions coincide at $T=0$, so $\epsilon(0)=0$ and therefore $\kappa=-\sum_k\alpha_k$. Substituting this into Equation~\eqref{eq:app-real} replaces each $\cos\omega_kT$ with $\cos\omega_kT-1$. Keeping $K$ frequencies gives Equation~\eqref{eq:e19-fit}, which still satisfies $\epsilon(0)=0$ after truncation. The constraint $A\ge0$ follows from Equation~\eqref{eq:spectrum-coefficients}, where $A$ is a sum of squares.
	
	At first order, $V$ is antisymmetric and real by construction, which means its diagonal disappears. If $V$ also has no coupling within degenerate eigenspaces populated by the initial state, then every $d_n$ is zero. Consequently, $A$ and every $\beta_k$ vanish, and the perturbative error is a sum of bounded cosines about a constant. At orders two and four the diagonal of $V_p$ is generally nonzero, so the quadratic envelope and the $T$-weighted sines are present.
	
	\subsection{The triangle-inequality form}
	\label{app:ansatz-bound}
	
	With the definitions of Equation~\eqref{eq:app-defs} and $|e^{i\Delta T}-1|=2|\sin(\Delta T/2)|$, applying the triangle inequality to the leading-order perturbation theory estimate in Equation~\eqref{eq:pt-error} gives
	\begin{equation}
		\begin{split}
			\epsilon_{\mathrm{PT}}^2(\delta t,T)\le{}&\delta t^{\,2p}\sum_n\Bigl(T\,|d_n|\\
			&+\sum_{m\notin D_n}\frac{2|W_{nm}|}{|\Delta_{nm}|}\bigl|\sin(\Delta_{nm}T/2)\bigr|\Bigr)^2 .
		\end{split}
		\label{eq:pt-triangle}
	\end{equation}
	Each square of a sum of $M_n$ nonnegative terms is at most $M_n$ times the sum of their squares, where $M_n$ counts the number of nonzero terms in row $n$. Then
	\begin{equation}
		\begin{gathered}
			\epsilon_{\mathrm{PT}}^2(\delta t,T)\le AT^2
			+\sum_n\sum_{m\notin D_n}B_{nm}\sin^2(\nu_{nm}T),\\
			A=\delta t^{\,2p}\sum_nM_n|d_n|^2,\qquad \nu_{nm}=\frac{|\Delta_{nm}|}{2},\\
			B_{nm}=\frac{4\,\delta t^{\,2p}M_n|W_{nm}|^2}{\Delta_{nm}^2}.
		\end{gathered}
		\label{eq:pt-bound}
	\end{equation}
	Here $A$ is the envelope coefficient of the bound, which is larger than that of the exact spectrum by the factors $M_n$. Every coefficient in Equation~\eqref{eq:pt-bound} is nonnegative, and every term is a quadratic envelope or a squared sinusoid. The phases that let the terms of Equation~\eqref{eq:pt-error} cancel each other are gone, so the right-hand side never falls below the perturbative estimate, at the cost of being loose by the factors $M_n$. Truncating Equation~\eqref{eq:pt-bound} to $K$ terms and fitting $A$, $B_k$ and $\nu_k$ instead of computing them gives Equation~\eqref{eq:revised}.
	
	\subsection{Fitting procedure}
	\label{app:ansatz-fitting}
	
	Three constraints on Equation~\eqref{eq:e19-fit} are needed for the fits to extrapolate at all. Frequencies are capped at the Nyquist limit $\omega_k\le\pi$, which removes the aliasing between a frequency and its reflection on an integer time grid. Section~\ref{sec:spectrum} shows that no true line is excluded by this cap in the six Hamiltonians examined there. Frequencies are floored at $\omega_k\ge\pi/\mathrm{span}$, where $\mathrm{span}=T_{\max}$ is the largest training time ($20$ or $100$). The window is taken to start at $T=0$, where $\epsilon(0)=0$ is imposed. This floor stops a very slow oscillation from imitating the quadratic envelope. Finally, a ridge penalty $\lambda\sum_k(\alpha_k^2+\beta_k^2)$ is applied to the amplitudes on a max-scaled target, leaving $A$ unpenalized. The penalty strength is chosen per term count on a split internal to the training window.
	
	The form is fitted to $y_q=\epsilon^2(T_q)$ with mean squared error loss. For fixed frequencies the model is linear in every other parameter, so the fit searches over the $\omega_k$ alone and solves for the rest by least squares.
	
	Equation~\eqref{eq:revised} is fitted with the same loss and the same constraints, rewritten for $\nu=\omega/2$. Frequencies are capped at $\nu_k\le\pi/2$ and floored at $\nu_k\ge\pi/(2\,\mathrm{span})$, and the ridge penalty becomes $\lambda\sum_kB_k^2$, again leaving $A$ unpenalized.
	
	\section{Asymmetric loss functions}
	\label{app:asym}
	
	A natural way to make a fitted Ansatz behave more like a bound is to bias its loss against underestimates. We tested this with the asymmetric squared loss
	\begin{equation}
		\mathcal{L}=\sum_q \gamma_q\bigl(\hat y_q-y_q\bigr)^2,
		\qquad
		\gamma_q=\begin{cases}w, & \hat y_q<y_q,\\ 1, & \hat y_q\ge y_q,\end{cases}
		\label{eq:asym-loss}
	\end{equation}
	with $y_q=\epsilon^2(T_q)$, $w\ge1$ and the same ridge penalty as in Appendix~\ref{app:ansatz-fitting}. For fixed frequencies the model is linear in its amplitudes, so the loss is minimized by iteratively reweighted least squares, updating the weights until the set of underestimated training points stops changing. The fits use the theory form of Equation~\eqref{eq:spectrum}, which is the real form of Equation~\eqref{eq:e19-fit} at orders two and four and keeps only the cosine lines at first order, where, under the conditions stated in Appendix~\ref{app:ansatz-real}, $A$ and every $\beta_k$ vanish in theory.
	
	The loss does what it is designed to do on the training window, and it does not carry that behavior into the far window. Table~\ref{tab:asym-w} compares the symmetric loss ($w=1$) with $w=4$ and $w=16$ on the 270 ten-qubit series in the hgbs-5 basis at $\delta t=0.5$, fitted on $T\le100$, at all three orders.
	
	Raising $w$ lifts the share of training points the fit lies above from 49 to 61 to 71 percent. The share of far-window points at or below the data stays between 60 and 64 percent, while the share of far-window predictions at or below zero doubles from 4.2 to 8.4 and 8.5 percent, and the median far-window log-MSE rises by factors of 2.7 and 3.8 for $w=4$ and $w=16$. At first order, where the theory form has no envelope, a heavier weight converts some underestimates into negative predictions rather than into overestimates.
	
	\begin{table*}[tbp]
		\centering
		\caption{The theory form at $K=10$ fitted on $T\le100$ with $w=1$, $4$ and $16$, on 270 ten-qubit series in the hgbs-5 basis at $\delta t=0.5$, 90 per order. ``Training over'' is the share of training points at which the fit lies above the simulated error. ``Far over'', ``far under'' and ``far $\le0$'' are the shares of far-window points ($T=1000$ to $1010$) at which the fit overestimates the simulated error, underestimates it while staying positive, or predicts $\epsilon^2\le0$. ``Far log-MSE'' is the median log-MSE of Equation~\eqref{eq:log-mse} over the far window.}
		\label{tab:asym-w}
		\begin{tabular}{lcrrrrr}
			\toprule
			$p$ & $w$ & training over & far over & far under & far $\le0$ & far log-MSE \\
			\midrule
			1   & 1  & 49\% & 21\% & 70\% & 9.2\% & 0.016 \\
			& 4  & 60\% & 23\% & 56\% & 21\% & 0.032 \\
			& 16 & 71\% & 24\% & 56\% & 19\% & 0.043 \\
			2   & 1  & 48\% & 60\% & 39\% & 0.6\% & $4.5\times10^{-5}$ \\
			& 4  & 62\% & 57\% & 42\% & 1.2\% & $5.3\times10^{-5}$ \\
			& 16 & 72\% & 54\% & 46\% & 0.3\% & $6.0\times10^{-5}$ \\
			4   & 1  & 49\% & 35\% & 63\% & 2.7\% & 0.00013 \\
			& 4  & 61\% & 38\% & 59\% & 3.2\% & 0.00039 \\
			& 16 & 71\% & 33\% & 61\% & 5.9\% & 0.00017 \\
			\midrule
			all & 1  & 49\% & 39\% & 57\% & 4.2\% & 0.00074 \\
			& 4  & 61\% & 39\% & 52\% & 8.4\% & 0.0020 \\
			& 16 & 71\% & 37\% & 55\% & 8.5\% & 0.0028 \\
			\bottomrule
		\end{tabular}
	\end{table*}
	
	The reason is that the Ansatz is oscillatory. The asymmetric loss acts only on the training window, where the fit is already nearly exact, and the cheapest way to lie above more of the training points is to enlarge or shift the oscillating terms so that they peak at the sampled times. A sinusoid pushed above the data at the training times must come back down by the same amount half a period later, so incentivizing an overprediction on the training data can result in a greater underprediction later on. The rising share of predictions at or below zero is a direct sign of this, since it means the oscillating terms have grown larger than the constant and envelope they oscillate about. Biasing the loss therefore trades accuracy for an apparent conservatism that does not survive extrapolation, and the main text uses the symmetric loss throughout.

	\bibliographystyle{apsrev4-2}
	\showtitleinbib
	\bibliography{fixapsbib,references}
	
\end{document}